\documentclass{raa}            
\IfFileExists{latexml.sty}{\usepackage{latexml}}{\newif\iflatexml\latexmlfalse}
\usepackage{graphicx,times}             \usepackage{color,bbding,rotating,verbatim}
\usepackage{natbib}
\usepackage{amssymb,amsmath}
\usepackage{mathtools}
\usepackage{booktabs}
\usepackage{subcaption}
\usepackage[pagebackref=true]{hyperref}
\usepackage{orcidlink}
\bibpunct{(}{)}{;}{a}{}{,}
\def\dd{\mathrm{d}}
\iflatexml
\else
\usepackage[UTF8,scheme=plain, punct=plain, zihao=false,fontset=none]{ctex} 
\fi

\begin{document}

  \title{A Radiation Transport Module Based on M1 Closure for the Athena++ MHD Code}

   \iflatexml
   \textit{Research in Astronomy and Astrophysics, in press (2026)}
   \else
   \volnopage{in press (2026)}         \setcounter{page}{1}          
   \fi
   \author{Shengtang Wang (王盛堂)       \inst{1}\,\orcidlink{0009-0004-6219-2439}
   \and Tianhao Li (李天皓)
      \inst{1}\,\orcidlink{0009-0006-3518-0808}
   \and Xue-Ning Bai
      \inst{1,2}\,\orcidlink{0000-0001-6906-9549}
   }

   \iflatexml
   \institute{Chen-Ning Yang Institute for Advanced Study, Tsinghua University,
             Beijing 100084, China\\
        \and
             Department of Astronomy, Tsinghua University, Beijing 100084, China;\\
             {\itshape Correspondence: xbai@tsinghua.edu.cn}\\
   {\small Received 18 February 2026; revised 14 August 2026; accepted 2 September 2026}}
   \else
   \institute{Chen-Ning Yang Institute for Advanced Study, Tsinghua University,
             Beijing 100084, China; {\it xbai@tsinghua.edu.cn}\\
        \and
             Department of Astronomy, Tsinghua University, Beijing 100084, China;\\
\vs\no
   {\small Received 18 February 2026; revised 14 August 2026; accepted 2 September 2026}}

   \fi

\abstract{We present the development of a radiation transport module for the Athena++ magnetohydrodynamic (MHD) code, which is based on two-moment formulation with M1 closure and reduced speed of light approximation. It employs implicit-explicit time integrators to handle radiation advection and stiff radiation-matter coupling terms, where we devise a forward-backward Lorentz transformation method to handle the implicit coupling terms in the comoving frame. We have validated the module with a suite of benchmark test problems in both Cartesian and curvilinear coordinates, including accurately reproducing the temperature structures of an irradiated protoplanetary disk. We have also derived a more physically consistent radiation outflow boundary condition for disk simulations.
}

   \authorrunning{S.-T. Wang, T.-H. Li \& X.-N. Bai }               \titlerunning{M1 Closure Radiation Transport for Athena++ }  
   \maketitle

\section{Introduction}           \label{sect:intro}

Radiative transfer plays a pivotal role in astrophysics, where radiation not only links physical processes to direct observables, but also serves as a primary channel for energy and momentum exchange and hence plays a dynamically important role governing the gas dynamics of many astrophysical systems.
For instance, radiative transfer underpins the entire stellar life cycle---from star formation
to atmospheric dynamics \citep{Eddington_1988}---and
becomes even more critical in the post-main-sequence evolution including supernova evolution \citep{CW1966}. The temperature structures of accretion disks, including protoplanetary disks and black hole accretion disks \citep{shakura1973}, are widely recognized to arise from the interplay between internal accretion heating, irradiation, and thermal emission with gas dynamics. Radiative feedback is also crucial in regulating galaxy evolution.
To comprehensively describe these astrophysical environments, radiative transfer equations must be integrated into the theoretical frameworks of hydrodynamics (HD) and magnetohydrodynamics (MHD), thereby laying the foundation for
radiation hydrodynamics (RHD) and radiation MHD (RMHD) models.

Solving the equation of radiation transport is highly non-trivial. 
It is hyperbolic in the optically thin regime and parabolic in the optically thick regime, requiring a method that can properly handle both regimes.
Another major challenge
arises from that the speed of light is usually much higher than characteristic speed of the system. Furthermore, in the optically thick regime, the radiation-matter coupling timescale can be very short which leads to extreme stiffness, necessitating implicit integration algorithms.
A number of numerical approaches have been explored to model radiation transport.
The Monte-Carlo method simulates the motion of photons, and can accurately reproduce the physical processes, but is sensitive to Poisson noise and struggles when coupled with hydrodynamics to solve time-dependent problems, especially in the optically thick regime. This method is more commonly employed for post-processing analysis (e.g., \citealt{2012ascl.soft02015D}). Alternatively, directly solving for the specific intensities over a discrete set of solid angles provides highly accurate solutions \citep{2012ApJS..199....9D,Jiang_2014,JiangIntensity}, but at substantial computational cost.
Another major category of methods for radiation transport is the moment-based methods, which take moments of the radiative transfer equation over the specific intensity, supplemented by a closure relation. The classic approaches include
flux-limited diffusion (FLD) and the M1 method. The FLD method solves for the evolution of the zeroth moment, the radiation energy density, and is closed by a relation for the first moment, the radiative energy flux
\citep{Levermore1981}. It has been widely adopted and implemented in astrophysical fluid dynamics codes (e.g.,  \citealt{GuangQi,2011ApJS..196...20Z, 2013A&A...559A..80K,2019A&A...631A..41C,2015A&A...574A..81R}).
The M1 method solves for both the radiation energy density and flux, and is closed by a relation for the second moment, the radiation pressure tensor
\citep{Levermore1984}, and it has become more commonly adopted in recent efforts in developing radiation hydrodynamics codes \citep{Gonzalez2007,Skinner2013ATR,MelonFuksman2019, He2024} .
Each of these methods exhibits advantages and inherent limitations depending on the specific application scenarios.
For instance, FLD generally requires a fully implicit solver that compromises parallelization efficiency, and the M1 method relies on the reduced speed of light approximation to alleviate timestep constraints. Both approaches suffer from information loss through the closures.

Athena++ \citep{Stone2020} is a widely used
Godunov MHD code for astrophysical fluid dynamics, featuring rich physics modules and flexibility in grid structure and coordinates including static and adaptive mesh refinement.
While it has already been equipped with a radiation transport module \citep{JiangIntensity} based on discrete ordinate method to solve the specific intensities over discrete solid angles,
we chose to implement another radiation transport module based on the M1 scheme under the reduced speed of light approximation. It has the advantage of being simpler, computationally less expensive, and more robust,
thus offering an alternative choice for studying radiation transport problems using Athena++.
In our implementation, we adopted the Harten-Lax-van Leer (HLL) and Harten-Lax-van Leer-Contact (HLLC) Riemann solvers \citep{HLL1983,HANAWA20149},
and implemented implicit-explicit algorithms for radiation-matter coupling. Specially, we developed a forward-backward Lorentz transformation iteration framework, which can significantly reduce computational costs for non-relativistic simulations.
To ensure compatibility, we modified the second-order van Leer (VL2, \citealt{VANLEER1979101}) and first-order Runge-Kutta time integrators, adapting them into implicit-explicit (IMEX) Runge-Kutta-type schemes \citep{PandR2005}. Furthermore, we integrated an asymptotic-preserving IMEX scheme into Athena++ \citet{He2024}. 
Finally, we proposed an outflow boundary condition suitable for the M1 radiation transport method.

This paper is structured as follows. Section 2 provides an overview of the radiative transfer physics underlying our model, derives the key RMHD equations used in this study, and introduces the detailed numerical algorithms in our implementation. Section 3 demonstrates the code's performance through a series of benchmark tests, and in Section 4 we summarize and conclude.

\section{The Governing Equations and Numerical Scheme}

\subsection{The Governing Equations}
The radiation magnetohydrodynamics equations \citep{Mihalas1984}
are as follows:
\begin{equation}
    \left\lbrace
    \begin{aligned}
    &\partial_t \rho+\nabla\cdot( \rho \vec v)=0, \\
        &\partial_t (\rho \vec v )+\nabla\cdot(\rho\vec{v}\vec{v}^{\top}+p\mathbb{I}+\mathbb{T}) = \vec G - \nabla\Phi, \\
    &\partial_t \left(\rho \varepsilon+\frac{1}{2}\rho v^2 +\frac{1}{2} B^2 \right)+\nabla\cdot\left[\vec v\left(\rho \varepsilon +p+\frac{1}{2}\rho v^2\right)+\vec {\mathcal {E}}\times\vec B\right]=c G^0, \\
        &\frac{1}{\hat c}\partial_t E+\nabla\cdot \left(\frac{\vec F}{c}\right)=-G^0, \\
    &\frac{1}{\hat c}\partial_t\left(\frac{\vec F}{c}\right) + \nabla\cdot \mathbb P=-\vec G, \\
    &\partial_t \vec B = \nabla \times \vec {\mathcal{E}}.
    \end{aligned}
    \right.
\end{equation}
Here, $\rho$ denotes the gas density in the lab frame, $\vec{v}$ denotes the gas velocity (with $v \coloneqq \left\Vert\vec{v}\right\Vert_2$), and $p$ denotes the gas pressure. $\mathbb{I}$ is the
identity tensor, and $\mathbb{T}$ is the magnetic stress tensor defined as
\begin{equation*}
    \mathbb T = -\vec B\vec B+\frac{1}{2}B^2\mathbb{I},
\end{equation*}
where $\vec{B}$ is the magnetic field (with $B \coloneqq \Vert\vec{B}\Vert_2$), and the magnetic permeability is set to 1 in code units. Also, $\Phi$ denotes the gravitational potential and $\varepsilon=p/(\gamma-1)$ is the internal energy density of the gas.
The electric field is denoted by $\vec {\mathcal{E}}$ throughout this paper, while $E$, $\vec{F}$, and $\mathbb{P}$ respectively denote the radiation energy, flux, and pressure tensor. The speed of light in vacuum is denoted by $c$, while $\hat{c}$ is the reduced speed of light (\citealt{rsla}) employed to relieve the timestep constraint of integration. We note that $\hat c$ is exclusively substituted for $c$ in time-derivative terms, ensuring that the steady-state solution ($\partial_t = 0$) remains unaltered.

The radiation-matter coupling terms can be denoted as a 4-vector $G^\lambda \coloneqq (G^0, \vec{G})$, describing the exchange of energy and momentum between radiation and matter.
Considering thermal emission,
their expressions are relatively simple in the local frame comoving with the gas:
\begin{equation}
\label{equ:Gcmv}
    G^0_0 = \sigma_0(E_0-aT_0^4),\quad \vec{G}_0 = (\sigma_0+\chi_0)\frac{\vec{F}_0}{c},
\end{equation}
where $\sigma_0$ and $\chi_0$ are the frequency-averaged absorption and scattering coefficients in the comoving frame, and $a$ denotes the radiation constant. Throughout this paper, the subscript `0' is used to denote quantities measured in the comoving frame, whereas those without the subscript correspond to the values measured in the lab frame.

The full solution $I_\nu$ to the radiative transfer equation (RTE) is a function of frequency $\nu$, time $t$, direction $\hat{n}$, and position. Consequently, solving such an equation is computationally intractable. A standard approach is to integrate the RTE over frequency and direction, yielding a sequence of equations, containing directional moments of $I_\nu$. Generally, the resulting evolution equation of the $n$th-order moment depends on the $(n+1)$th-order moment. A viable strategy, as proposed by \cite{Levermore1981} and \cite{Levermore1984}, is to truncate the series of equations and retain only the first few moment equations, for quantities with clear physical significance, such as radiation energy, flux, and pressure tensor. However, this truncation necessitates a closure relation in the last preserved moment equation to eliminate dependency on higher-order moments. The method of retaining radiation energy $E$ and flux $\vec F$, while prescribing radiation pressure tensor $\mathbb{P}$ as a fixed function of $E$ and $\vec F$, is referred to as the M1 method. Various closure relations have been explored in the literature, with the most widely adopted one at present being
\begin{equation}
    \mathbb P = E\left(\frac{1-\xi}{2}\mathbb I + \frac{3\xi-1}{2}\hat n\hat n\right),
\end{equation}
where 
\begin{equation}\label{equ:xi-f}
    \xi = \frac{3+4f^2}{5+2\sqrt{4-3f^2}}=\frac{5-2\sqrt{4-3f^2}}{3},
\end{equation}
with $\hat{n}\coloneqq{\vec{F}}/{\Vert \vec{F} \Vert_2}$ and $f\coloneqq\Vert{\vec{F}\Vert_2/(cE)}$. Here, $f$ is also referred to as the Eddington factor, satisfying $f^2 \leqslant \xi \leqslant 1$. This closure relation can describe a full collimated beam ($f=1$) or a relativistically boosted isotropic distribution ($f<1$). In the subsequent sections of this paper, this assumption is adopted, as it is an acceptable approximation for most astrophysical environments. For certain specialized problems, more precise descriptions can be attained by modifying the form of $\xi$.

While we have written down the full RMHD equations, the magnetic field is largely decoupled from the radiation subsystem; thus
we simplify the problem to pure  
radiation hydrodynamics.
Additionally, while this work focuses on non-relativistic flows, our method
remains readily applicable to special relativity.

\subsection{Time Integrator: Overview}
 As the difficulties we have mentioned in introduction, we adopt an Implicit-Explicit (IMEX)-like approach, where non-stiff terms are integrated explicitly, whereas stiff source terms are treated implicitly.

For convenience, we use $\mathcal{H}$ and $\mathcal{R}$ to denote the zeroth vector of the energy-momentum tensor for the gas and the radiation, respectively. In the non-relativistic limit, they can be simplified as
\begin{equation}
    \mathcal{H}\coloneqq (\rho\varepsilon+\rho v^2/2,\rho c \vec v ),\quad \mathcal{R}\coloneqq(E,{\vec F}/{c}).
\end{equation}
Then, the evolution equations can be cast into a unified conservation law form: 
\begin{equation}
    \partial_t U+\nabla\cdot\mathcal{F}(U)=\mathcal{S}_{\mathrm{non-stiff}}(U)+\mathcal{S}_{\mathrm{stiff}}(U),
\end{equation}
where $U$ denotes the variables $\rho$, $\mathcal{H}$, or $\mathcal{R}$; $\mathcal{F}$ denotes the corresponding flux. $\mathcal{S}_{\mathrm{non-stiff}}$ and $\mathcal{S}_{\mathrm{stiff}}$ represent the non-stiff source terms and the stiff source terms, respectively. Dissipation terms (for example, Ohmic resistivity and fluid viscosity) can usually be incorporated as non-stiff source terms, as they are usually numerically stable. 

The simplest implementation of the IMEX scheme is
\begin{equation}
    \frac{U^{(n+1)}-U^{(n)}}{\Delta t}+\nabla\cdot\mathcal{F}(U^{(n)})=\mathcal{S}_{\mathrm{non-stiff}}(U^{(n)})+\mathcal{S}_{\mathrm{stiff}}(U^{(n+1)}), 
\end{equation} 
where $U^{(n)}$ is the value of $U$ after the $n$-th step, and $\Delta t$ denotes the timestep of the $(n+1)$-th step (adaptively adjusted during simulation, with the subscript $n$ omitted in subsequent expressions for brevity). This scheme, referred to as IMEX-EU in the code, incorporates a forward-Euler integration of the non-stiff source terms and a backward-Euler integration of the stiff terms. To improve flexibility, a modified van Leer 2 (VL2) scheme is implemented as well, with
\begin{equation}
\begin{aligned}
    \frac{U^{(n+{1}/{2})}-U^{(n)}}{\Delta t/2}+\nabla\cdot\mathcal{F}(U^{(n)})&=\mathcal{S}_{\mathrm{non-stiff}}(U^{(n)})+\mathcal{S}_{\mathrm{stiff}}(U^{(n+{1}/{2})}), \\
    \frac{U^{(n+1)}-U^{(n)}}{\Delta t}+\nabla\cdot\mathcal{F}(U^{(n+{1}/{2})})&=\mathcal{S}_{\mathrm{non-stiff}}(U^{(n+1/2)})+\mathcal{S}_{\mathrm{stiff}}(U^{(n+1)}).
\end{aligned}
\end{equation}
This method is referred to as IMEX-VL2 in the code. We note that this scheme is only first-order accurate for stiff terms (but exhibits smaller errors than IMEX-EU), while second-order accuracy is achieved for the non-stiff terms. Additionally, we have implemented in Athena++ an asymptotic-preserving IMEX integrator (developed by \citealt{Chu2019} and implemented in \citealt{He2024}). The scheme is expressed as 
\begin{equation}
\begin{aligned}
    \frac{U^*-U^{(n)}}{\Delta t}+\nabla\cdot\mathcal{F}(U^{(n)})&{}=\mathcal{S}_{\mathrm{non-stiff}}(U^{(n)})+\mathcal{S}_{\mathrm{stiff}}(U^*),  \\
    \frac{U^{(n+1)}-U^{(n)}}{\Delta t}+\frac{1}{2} \Bigl(\nabla\cdot\mathcal{F}(U^{(n)})&{}+ \nabla\cdot \mathcal{F}(U^*)\Bigr) \\
    &{}=\frac{1}{2}\left(\mathcal{S}_{\mathrm{non-stiff}}(U^{(n)})+\mathcal{S}_{\mathrm{non-stiff}}(U^*)\right) \\
    &{}\quad +\frac{1}{2}\left(\mathcal{S}_{\mathrm{stiff}}(U^*)+\mathcal{S}_{\mathrm{stiff}}(U^{(n+1)})\right).
\end{aligned}
\end{equation}
This scheme is referred to as IMEX-PA in the code. The intermediate state $U^*$ from the first stage serves as the half-step value for the explicit flux divergence in the second stage, yielding the full update sequence $U^{(n)}\to U^*\to U^{(n+1)}$. In this scheme, each step only requires an implicit solution for one new stiff term, i.e. $\mathcal{S}_{\mathrm{stiff}}(U^*)$ in the first step and $\mathcal{S}_{\mathrm{stiff}}(U^{(n+1)})$ in the second step.

The simulation timestep $\Delta t$ is constrained by the Courant-Friedrichs-Lewy (CFL) condition (\citealt{CFL1928}), which limits the timestep according to the time it takes for the signal speeds within the system to cross a grid cell: 
\begin{equation}
    \Delta t\leqslant {\mathrm{CFL}} \cdot \min \left\{\frac{\Delta x_i}{C_i}\right\},
\end{equation}
where $\mathrm{CFL}$ denotes the CFL number (typically taken as $0.3$ in our tests), $\Delta x_i$ represents the cell width, and $C_i$ is the fastest signal speed in the $i$-th direction.

Following \citet{Skinner2013ATR}, the eigenvalues of the radiation transport subsystem in direction $i$, in the absence of scattering and absorption, are given by
\begin{equation}
\label{equ:v13}
    \eta_{i1,i3}=\frac{1}{\sqrt{4-3f^2}}\left(f_i\pm\sqrt{\frac{2}{3}\left(4-3f^2-\sqrt{4-3f^2}\right)+2f_i^2\frac{f^2-1}{2-f^2+\sqrt{4-3f^2}}}\right)
\end{equation}
and
\begin{equation}
\label{equ:v2}
    \eta_{i2}=\frac{3f_i}{2+\sqrt{4-3f^2}},
\end{equation}
where $f_i\coloneqq{F_i}/{cE}$, $F_i$ representing the radiation flux in direction $i$. With the reduced speed of light $\hat c$, the corresponding three signal speeds are $\hat c\eta_{i1},\hat c\eta_{i2},\hat c\eta_{i3}$. As can be observed from the expressions, the signal speeds scale with the speed of light, which explains why a reduced speed of light is effective in relieving the constraint on timesteps. It is noted that special technical treatments are necessary for cases with $f\approx1$ to avoid numerical singularity, details of which are provided in Section \ref{sec:csig}.

\subsection{The Explicit Part}
We adopt distinct numerical schemes for the explicit and implicit components of the evolution equations. The explicit parts include the flux divergence term, the gravitation term, and the geometric source terms in curvilinear coordinates. Following the methodology of Athena++, we use the Godunov approach. The classical Godunov approach can be decomposed into three principal steps: reconstructing variables, solving the Riemann problem, and updating conserved variables via flux divergence.

The reconstruction step aims to obtain the values of primitive variables ($E$ and $\vec{f}\coloneqq(f_1, f_2, f_3)^{\top}$ for the radiation subsystem) on both sides of a cell interface from conserved variables. We utilize the same reconstruction methods as Athena++, namely the first-order donor cell method, the second-order piecewise linear method, and the third-order piecewise parabolic method \citep{Stone2020}. 

After interface variable reconstruction, we next solve a Riemann problem at each interface. For general MHD equations, Athena++ has already implemented a suite of Riemann solvers. To incorporate the radiation subsystem, we have developed two Riemann solvers: the HLL solver and the HLLC solver. Detailed derivations are provided in Section 3.2-3.3 of \cite{MelonFuksman2019}. 

Once interface Riemann fluxes are obtained, the flux divergence terms (a core component of the conservation law) are computed. To generalize to orthogonal curvilinear coordinate systems, we further include terms arising from purely geometric effects (i.e., the geometric source terms, resulting from the rotation of the fluxes) that do not involve spatial derivatives. We consider two common curvilinear coordinates: the cylindrical coordinates $(r,\phi,z)$ and the spherical coordinates $(r,\theta,\varphi)$. For M1 radiation, these terms appear in the evolution equations of the radiation flux $\vec F$, with the expressions
\begin{equation}
\begin{aligned}
    (\partial_t F_r)|_{\mathrm{geo,cyl}} &= c\hat c \left(\frac{1}{r}\right) \left[(\eta-1)\left(\frac{E}{3}\right)+\frac{3}{(2+\eta)E}\frac{F_\varphi^2}{c^2}\right], \\
    (\partial_t F_\phi)|_{\mathrm{geo,cyl}} &= -c\hat c \left(\frac{1}{r}\right)\frac{3}{(2+\eta)E}\frac{F_r F_\varphi}{c^2},
\end{aligned}
\end{equation}
for cylindrical coordinates and 
\begin{equation}
\begin{aligned}
    (\partial_t F_r)|_{\mathrm{geo,sph}} &= c\hat c\left(\frac{1}{r}\right)\left[2(\eta-1)\left(\frac{E}{3}\right)+\frac{3}{(2+\eta)E}\frac{F_\theta^2+F_\varphi^2}{c^2}\right], \\
    (\partial_t F_\theta)|_{\mathrm{geo,sph}} &= c\hat c\left(\frac{1}{r}\right)\left\{\left[(\eta-1)\left(\frac{E}{3}\right) + \frac{3}{(2+\eta)E}\frac{F_\varphi^2}{c^2}\right]\cot\theta - \frac{3}{(2+\eta)E}\frac{F  F_\theta}{c^2}\right\}, \\
    (\partial_t F_\varphi)|_{\mathrm{geo,sph}} &= -c\hat c\left(\frac{1}{r}\right)\frac{3}{(2+\eta)E}\frac{(F +F_\theta\cot\theta)F_\varphi}{c^2},
\end{aligned}
\end{equation}
for spherical coordinates, where $\eta=\sqrt{4-3f^2}$.
For systems incorporating other physical processes, we provide an interface for users to add custom pressure tensor contributions. Similar to the treatment of the MHD subsystem in Athena++, we utilize the Riemann fluxes at two surfaces, instead of the explicit expressions mentioned above, in directions related to angular momentum (i.e., the $\phi, \varphi$ direction). This eliminates discrete errors and ensures that angular momentum carried by radiation is conserved to machine precision.

\subsection{Implicit Source Terms}

Since we incorporate multi-stage integrators (such as IMEX-VL2), for generality, we first analyze a single integration stage (a full time step can comprise multiple such stages) with a time duration of $\Delta t$. After completing the explicit integration of the flux divergence and non-stiff source terms for this stage, the only remaining task is to treat the stiff radiation-matter coupling source terms implicitly, which necessitates numerical iteration. Notably, the reduced speed of light approximation breaks the energy conservation of the combined radiation-matter system $\mathcal{H}+\mathcal{R}$, but instead admits a new conserved quantity $\mathcal{P}\coloneqq \mathcal{H}+(c/\hat{c})\mathcal{R}$.
Let $\mathcal{H}^{\mathrm{ex}}$ and $\mathcal{R}^{\mathrm{ex}}$ denote the values of $\mathcal{H}$ and $\mathcal{R}$ after the explicit integration of this stage, and $\mathcal{H}^{\mathrm{im}}$ and $\mathcal{R}^{\mathrm{im}}$ denote those after the implicit integration. Since the coupling term $G^\lambda$ does not affect the gas density, $\rho^{\mathrm{im}} = \rho^{\mathrm{ex}}$ holds throughout the implicit integration. The integration scheme can then be expressed as
\begin{equation}
\label{equ:srcDif}
\left\lbrace
\begin{aligned}
    \frac{\mathcal{H}^{\mathrm{im}}-\mathcal{H}^{\mathrm{ex}}}{c\Delta t} &= G^{\lambda}\left(\mathcal{H}^{\mathrm{im}},\mathcal{R}^{\mathrm{im}},\rho^{\mathrm{im}}\right),\\
    \frac{\mathcal{R}^{\mathrm{im}}-\mathcal{R}^{\mathrm{ex}}}{\hat{c} \Delta t} &= -G^{\lambda}\left(\mathcal{H}^{\mathrm{im}},\mathcal{R}^{\mathrm{im}},\rho^{\mathrm{im}}\right).
\end{aligned}
    \right.
\end{equation} 
We solve the above system of equations using the Newton-Raphson iteration, which requires constructing a residual function $\mathbb{F}$, whose root corresponds to the solution. The residual function is defined as 
\begin{equation}
    \mathbb{F}\left(\mathcal{H}^{\mathrm{im}},\mathcal{R}^{\mathrm{im}}\right)=
    \begin{pmatrix}
        \mathcal{H}^{\mathrm{ex}}\\ \mathcal{R}^{\mathrm{ex}}
    \end{pmatrix}+\begin{pmatrix}
        cG^{\lambda}\left(\mathcal{H}^{\mathrm{im}},\mathcal{R}^{\mathrm{im}}\right)\\ -\hat{c}G^{\lambda}\left(\mathcal{H}^{\mathrm{im}},\mathcal{R}^{\mathrm{im}}\right)
    \end{pmatrix}\Delta t -\begin{pmatrix}
        \mathcal{H}^{\mathrm{im}}\\ \mathcal{R}^{\mathrm{im}}
    \end{pmatrix}.
\end{equation}
While this system appears to involve eight variables, the conserved quantity $\mathcal{P}$ reduces the number of degrees of freedom to 4. The Jacobian matrix of $\mathbb{F}$ with respect to $(\mathcal{H}^{\mathrm{im}},\mathcal{R}^{\mathrm{im}})$ can be written as:
\begin{equation}
    J=\begin{pmatrix}
        c\Delta t\frac{\partial G^{\lambda}}{\partial \mathcal{H}}-\mathbb{I} && c\Delta t\frac{\partial G^{\lambda}}{\partial \mathcal{R}} \\ 
        -\hat{c}\Delta t\frac{\partial G^{\lambda}}{\partial \mathcal{H}} && -\hat{c}\Delta t\frac{\partial G^{\lambda}}{\partial \mathcal{R}}-\mathbb{I}
    \end{pmatrix},
\end{equation}
where $\mathbb{I}$ denotes the $4\times 4$ identity matrix. Let the superscript $[k]$ denote the variables after the $k-$th iteration, then, by leveraging the conservation law $\mathcal{P}^{[k]}=\mathcal{P}^{\mathrm{ex}}$, after some algebraic simplification, the final iteration scheme is derived as (see Appendix \ref{sec:iterderive})
\begin{equation}
\label{equ:iter}
\begin{aligned}
    \begin{pmatrix}\mathcal{H}^{[k+1]}\\ 
        \mathcal{R}^{[k+1]}
    \end{pmatrix}&=\begin{pmatrix}\mathcal{H}^{[k]}\\ 
        \mathcal{R}^{[k]}
    \end{pmatrix}-J^{-1}\mathbb{F}\left(\mathcal{H}^{[k]},\mathcal{R}^{[k]}\right)\\
    &=\begin{pmatrix}\mathcal{H}^{[k]}\\ 
        \mathcal{R}^{[k]}
    \end{pmatrix}-\begin{pmatrix}-\frac{c}{\hat{c}}\left(\mathbb{I}+\hat{c}\Delta t\frac{\partial G^{\lambda}}{\partial \mathcal{R}}-c\Delta t\frac{\partial G^{\lambda}}{\partial \mathcal{H}}\right)^{-1}\left(\mathcal{R}^{[k]}-\mathcal{R}^{\mathrm{ex}}+\Delta t\hat{c}G^{\lambda}\right) \\ 
        \left(\mathbb{I}+\hat{c}\Delta t\frac{\partial G^{\lambda}}{\partial \mathcal{R}}-c\Delta t\frac{\partial G^{\lambda}}{\partial \mathcal{H}}\right)^{-1}\left(\mathcal{R}^{[k]}-\mathcal{R}^{\mathrm{ex}}+\Delta t\hat{c}G^{\lambda}\right)
    \end{pmatrix},
\end{aligned}
\end{equation}
where ${\partial G^{\lambda}}/{\partial \mathcal{H}}$ and ${\partial G^{\lambda}}/{\partial \mathcal{R}}$ represent derivatives evaluated at $\mathcal{H}=\mathcal{H}^{[k]}$ and $\mathcal{R}=\mathcal{R}^{[k]}$ (their full expressions are given in Appendix \ref{sec:eqs}). This approach involves manipulation of $4\times 4$ matrices.

From the above expressions, it is evident that the primary complexity lies in the calculation of $\partial G^\lambda/\partial \mathcal{H}$ and $\partial G^\lambda/\partial \mathcal{R}$. A key challenge in calculating the Jacobian is that the source term $G^{\lambda}$ does not explicitly depend on $\mathcal{H}$ (see Eq. \eqref{Gsim}). Instead, it depends on the dimensionless gas velocity $\vec{\beta}$ and the gas temperature $T_0$. Therefore, we use the chain rule to compute
\begin{equation}
    \frac{\partial G^\lambda}{\partial \mathcal{H}}=\frac{\partial G^\lambda}{\partial(T_0,\vec\beta)}\frac{\partial(T_0,\vec\beta)}{\partial \mathcal{H}}=\frac{\partial G^\lambda}{\partial(T_0,\vec\beta)}J_{\mathcal{H}},\quad J_{\mathcal{H}}\coloneqq \frac{\partial(T_0,\vec\beta)}{\partial \mathcal{H}}.
\end{equation}
Here we introduce the Jacobian matrix $J_{\mathcal{H}}$, which relates the hydrodynamic state variables $(T_0,\vec{\beta})$ to the energy-momentum vector $\mathcal{H}$. Then in principle, we can obtain the full expressions for the derivatives. However, the derivatives evaluated in the lab frame are complex, with simplification of the expressions only possible when $\beta=0$; this led us to consider evaluating the Jacobian in the comoving frame with the gas, described below.

\subsubsection{The Comoving Frame Iteration Scheme}
We perform the calculation at each iteration in the instantaneous comoving frame with velocity $\vec{v}^{[k]}$, which means that we solve a radiation-gas coupling problem in the $\vec{v}^{[k]}$ frame. In doing so, we first transform all fluid and radiation variables $(\mathcal{H}^{[k]}, \mathcal{R}^{[k]})$ to this comoving frame at each individual cell.
In such a reference frame, the derivatives of $G^{\lambda}$ are substantially simplified (see Appendix \ref{sec:eqs} for derivation).
The results are
\begin{equation}
\label{eq:pGcomov}
\begin{aligned}
    \frac{\partial G^{\lambda}}{\partial E} &= \sigma_0\begin{pmatrix}
            1 \\ \vec{0} 
        \end{pmatrix},\quad     \frac{\partial G^{\lambda}}{\partial F_{\alpha}}=(\sigma_0+\chi_0)\begin{pmatrix}
            0 \\ \hat\alpha  
        \end{pmatrix}, \quad \frac{\partial G^{\lambda}}{\partial T_0}=-4\sigma aT_0^3\begin{pmatrix}
            1 \\ \vec 0
        \end{pmatrix}, \\
    \frac{\partial G^{\lambda}}{\partial \beta_{\alpha}} &= -(\sigma_0+\chi_0) \begin{pmatrix}
            { F_{\alpha}}/{c} \\ \frac{(\eta-1)E}{3}\hat\alpha+\frac{3 F_\alpha}{(2+\eta)c}\vec f
        \end{pmatrix} + \left(\chi_0E-\sigma aT_0^4\right)\begin{pmatrix}
            0\\ \hat\alpha
        \end{pmatrix}+2\chi_0\frac{ F_{\alpha}}{c}\begin{pmatrix}
            1 \\ \vec{0} 
        \end{pmatrix},
\end{aligned}
\end{equation}
where $\eta=\sqrt{4-3f^2}$ and $\hat\alpha$ denotes the unit vector in direction $\alpha\ ( \alpha=x,y,z)$. Using $\mathcal{H}=\left(\rho\varepsilon+\frac{1}{2}\rho v^2, \rho c\vec v\right)$, we have \begin{equation}
    J_{\mathcal{H}}^{-1}=\begin{pmatrix}
        \rho\frac{\partial \varepsilon}{\partial p}\frac{\partial p}{\partial T_0} & 0 \\ \rho\vec v c & \rho c^2 \mathbb I
    \end{pmatrix},\quad\Rightarrow\quad
    J_\mathcal{H}=\begin{pmatrix}
        \left(\frac{\partial p}{\partial T_0}\frac{\partial \varepsilon}{\partial p}\right)^{-1}& 0\\ 
        0 & \mathbb{I}/(\rho c^2)
    \end{pmatrix}\ ,
\end{equation} where we have taken $v=0$ to invert the matrix in the comoving frame. After one iteration in the comoving frame, we transform all variables back to the lab frame to obtain $(\mathcal{H}^{[k+1]}, \mathcal{R}^{[k+1]})$. In the next iteration, a new $\vec{v}^{[k+1]}$ is calculated, and the next iteration (with the new Jacobian) is done in the $\vec{v}^{[k+1]}$ frame. 
Through this strategy, we ensure that we always do the iteration where the gas has a vanishing velocity, which significantly simplifies the calculations. 
\footnote{The simplification lies in evaluating the Jacobian $J_{\mathcal H}$ at $v=0$ in the comoving frame, which introduces an $\mathcal{O}(\Delta v/c)$ error in the Newton-Raphson update step, where $\Delta v$ is the velocity correction per iteration. This error affects only the convergence rate, not the converged solution: as the iteration converges, $\Delta v\to 0$ and the approximate Jacobian becomes exact. The convergence criterion is evaluated in the lab frame using the full, unapproximated variables. This approach is compatible with Galilean invariance in non-relativistic MHD and preserves the correct thermal equilibrium in moving fluids.}

\subsubsection{The Workflow}
Iterating via the Newton-Raphson method to find the solution requires the function to be monotonic over the interval between the initial guess and the target root. However, it can be shown that this condition is not guaranteed to hold (see Appendix \ref{sec:nonmono}) for the radiation-matter coupling term. To avoid potential numerical issues, we impose an empirical iteration upper limit of $N_{\max,\mathrm{iter}}=10$ iterations, a value we find sufficient for most convergent cases. If this limit is reached before convergence ($\Vert \mathcal{R}^{[n+1]}-\mathcal{R}^{[n]}\Vert<3\times 10^{-8} E^{[n+1]}$) is achieved, we halve the current time step and restart the iteration from scratch until convergence is achieved.

Therefore, the full iteration workflow is summarized as follows:

STEP 1: Convert $\mathcal{H}^{[k]}$ to the gas velocity $\vec{v}^{[k]}$ and temperature $T_0^{[k]}$. This is the only step in which relativistic and non-relativistic cases differ. The subsequent Lorentz transformation is then based on the velocity $\vec{v}^{[k]}$.

STEP 2: Transform $\mathcal{R}^{[k]}$ to the gas comoving frame, denoted as $\mathcal{R}^{[k]}_0$.

STEP 3: Use $\mathcal{R}^{[k]}_0$ and $T_0^{[k]}$ to compute the comoving-frame  coupling term $G^{\lambda}_0$ and its derivatives, then apply Eq. \eqref{equ:iter} to obtain the updated comoving-frame value $\mathcal{R}^{[k+1]}_0$.

STEP 4: Convert $\mathcal{R}^{[k+1]}_0$ back to the lab frame to obtain $\mathcal{R}^{[k+1]}$.

STEP 5: Update the lab-frame value $\mathcal{H}^{[k+1]}$ using $\mathcal{H}^{[k+1]}=\mathcal{P}-({c}/\hat{c})\mathcal{R}^{[k+1]}$.

STEP 6: Evaluate the convergence criterion. If satisfied, terminate the iteration; if not and the iteration count is less than $N_{\max,\mathrm{iter}}$, return to STEP 1; if the iteration count reaches $N_{\max,\mathrm{iter}}$, trigger time-step halving and restart the workflow from STEP1.

To quantify the computational overhead of the implicit iteration, we performed benchmark tests on the same local disk problem over $10^4$ steps under three configurations: (1) pure hydrodynamics (no radiation), (2) radiation with 1 iteration per stage, and (3) radiation with adaptive iteration (up to 10 iterations) per integration stage. The benchmark results show that the computational cost of each iteration is roughly $1/3$ that of the pure hydrodynamics calculation, and the median number of iterations required for convergence is $2-3$. Thus, the total cost of the radiation update is comparable to that of the hydrodynamic part. This is substantially lower than solving the full discrete-ordinate transport equation, which typically requires many more iterations per time step \citep{JiangIntensity}. On the other hand, note that the discrete-ordinate scheme of \citet{JiangIntensity} is fully implicit with the time step set by the standard MHD CFL condition. We estimate that our method is faster when $\hat c \lesssim \mathcal{M} V_{\rm MHD}$ with $\mathcal{M} \sim 100$, where $V_{\rm MHD}$ is the largest MHD velocity in the simulation. Therefore, which method is faster for a complete simulation depends on the specific problem.

\section{Benchmark Tests}
To verify the numerical accuracy of our radiative transfer module and evaluate its computational performance, we selected representative benchmark tests from the literature \citep{Gonzalez2007, MelonFuksman2019}, with some minor modifications (detailed in each subsection). In all benchmark simulations, we exclude magnetic fields, thermal conduction, and viscosity, to test the radiative transfer module in a well-controlled setup. 

\subsection{Riemann Problem Test}
To validate the implementation of the Riemann solvers, we conducted 1D benchmark tests following the setup described in \cite{MelonFuksman2019}. The gas opacity was set to zero, and the speed of light was normalized to unity. The computational domain was $x\in\left[-20,20\right]$, divided into 256 cells. Reference solutions (treated as ``exact'' for comparison) were obtained via high-resolution simulations with $2^{16}=16,384$ cells. We considered two cases, representing the general $F<cE$ regime (Case 1) and the free-streaming limit $F\approx cE$ (Case 2), respectively, with the initial radiation vector set as follows:
\begin{equation}
    \mathcal{R}_1=\left\lbrace \begin{aligned}
        &(1,0,{1}/{2},0
        ), & x<0 ,\\
        &(1,0,0,0), &x\geqslant0,
    \end{aligned} \right.
    \label{eq:RPtestcase1}
\end{equation} 
for Case 1 and 
\begin{equation}
    \mathcal{R}_2=\left\lbrace \begin{aligned}
        &({1}/{10},{1}/{10},0,0), & x<0, \\
        &(1,0,1,0), &x\geqslant0,
    \end{aligned} \right.
    \label{eq:RPtestcase2}
\end{equation}
for Case 2.

\begin{figure}[htbp]
  \centering
  \begin{subfigure}[b]{0.49\textwidth}
    \includegraphics[height=6cm]{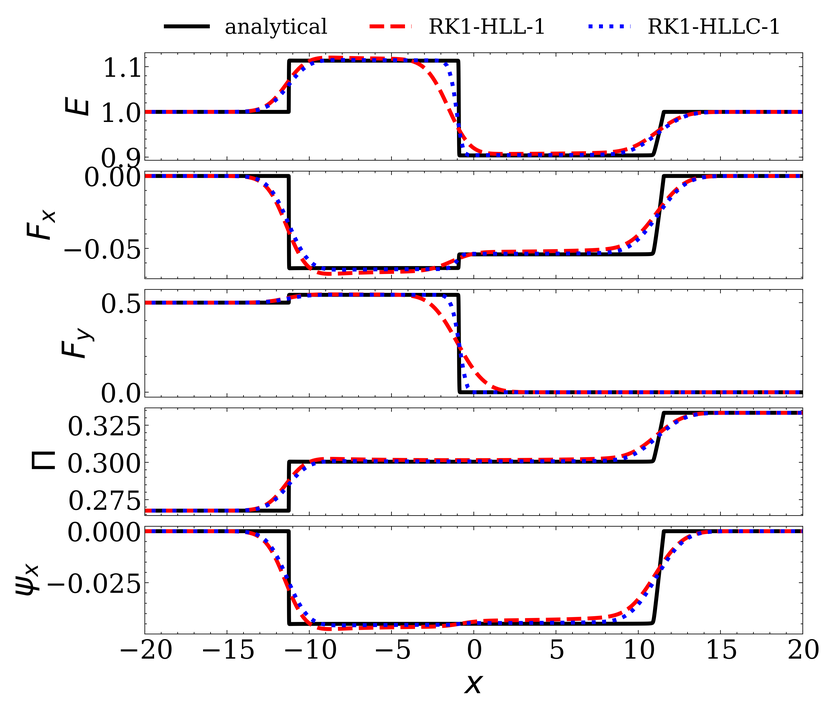}
    \label{fig:hll0-ini}
  \end{subfigure}
  \begin{subfigure}[b]{0.49\textwidth}
    \includegraphics[height=6cm]{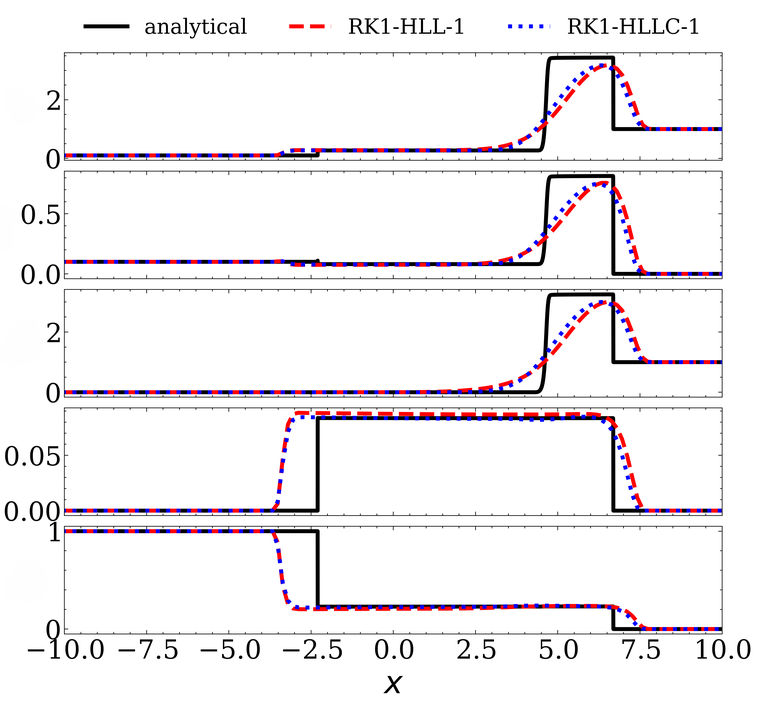}
    \label{fig:subfig13}
  \end{subfigure}
  \caption{Profiles of radiation energy $E$, radiation fluxes $F_x$, $F_y$, equivalent radiation pressure $\Pi$, and radiation contact wave speed $\Psi_x$ are shown for the Riemann problem tests. Left panel: Case 1 corresponding to Eq. \eqref{eq:RPtestcase1}; Right panel: Case 2 corresponding to Eq. \eqref{eq:RPtestcase2}. Solid black line: Exact solution; Red dashed line: HLL Riemann solver with a first-order time integrator; Blue dotted line: HLLC Riemann solver with a first-order time integrator. Donor-cell reconstruction was used for all simulations.}
  \label{fig:int2}
\end{figure}

The profiles of radiation energy ($E$), radiation flux in $x$- and $y$-directions ($F_x$ and $F_y$) are shown in Fig. \ref{fig:int2}. To further compare our results with \cite{MelonFuksman2019}, we also plot the equivalent radiation pressure $\Pi\coloneqq(1-\xi)E/2$ and the radiation contact wave speed in $x$ direction $\Psi_x\coloneqq{3F_x}/[(2+\sqrt{4-3f^2})E]$. 

As observed from the results, we can reproduce the waves in the Riemann problems when compared with the exact solution; $\Pi$ and $\Psi_x$ remain constant across the contact wave. Deviations from the exact solutions can be observed, but they are at a comparable level to those reported in \cite{MelonFuksman2019}. We further tested the different time integrators listed in the previous section and confirmed that the differences between the time integrators are not visibly distinguishable. As can be seen from the results, the performance of HLLC and HLL can be similar, but the HLLC solver significantly improves the resolution for the contact discontinuity (e.g., the middle discontinuity in the left panel of Fig. \ref{fig:int2}), as expected.

\subsection{Free-streaming Beam}
The free-streaming beam test is a canonical benchmark for multidimensional radiative transfer (e.g., \citealt{Richling, Gonzalez2007, MelonFuksman2019}), designed to assess the numerical dissipation and directional propagation accuracy in pure advection problems (i.e., no radiation-matter coupling). We conduct tests in three coordinate systems: Cartesian, cylindrical, and spherical coordinates. This configuration demonstrates the versatility of the code while ensuring systematic validation of computational accuracy across different geometries. In all tests in this subsection, we ignore the radiation-matter coupling terms, i.e., $\sigma_0=\chi_0=0$. Tests are conducted using HLL and HLLC Riemann solvers, with donor cell and piecewise linear reconstruction schemes. For clarity, we also use Cartesian coordinates to describe tests in curvilinear coordinates, with the following relationships:  $(x,y,z)=(r\cos\phi,r\sin\phi,z)$ for cylindrical coordinates and $(x,y,z)=(r\sin\theta\cos\varphi, r\sin\theta\sin\varphi, r\cos\theta)$ for spherical coordinates. 

The beam tests are initialized with a uniform background radiation energy density $E=10^4{\mathrm{erg/cm^3}}$ and zero radiation flux. In addition, we inject a collimated beam from one boundary of the computational domain, with energy density $E=10^{12}{\mathrm{erg/cm^3}}$ and radiation flux $\vec F=cE\hat n$, where $\hat n$ is the direction of the beam (listed in Table \ref{tab:beam}). The beam directions are intentionally selected to ensure that the beams cross cell faces and corners during propagation. The injection locations and simulation resolutions are also listed in Table \ref{tab:beam}. In both cylindrical and spherical coordinates, the radial grid is logarithmic-linear to maintain a constant cell aspect ratio. Zero-gradient outflow boundary conditions are applied to the domain boundaries, except in the injection regions. After a steady state is established, we extract a planar slice from each test, within which the beam propagates.

\begin{figure}[htbp]
    \centering
    \includegraphics[width=0.99\linewidth]{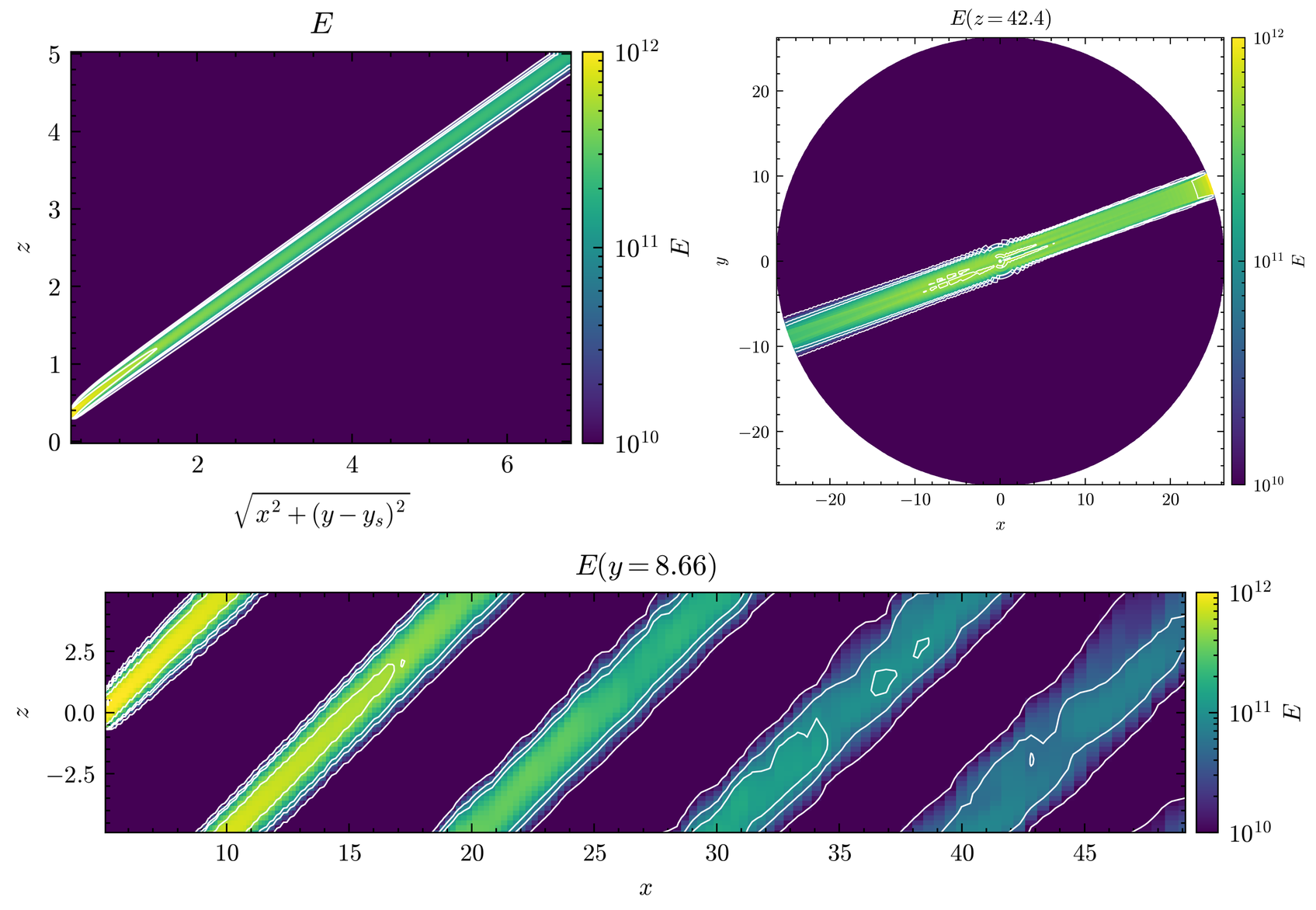}
    \caption{Radiation energy density in the free-streaming beam test, together with the associated contours to enhance visual contrast. Top Left: Cartesian coordinate; Top Right: Spherical coordinate; Bottom: Cylindrical coordinate. All the simulations use piecewise linear reconstruction and HLL Riemann solver. }
    \label{fig:streaming}
\end{figure}

Our results show that the beam can propagate within a single cell column when injected along the rectilinear grid directions ($x,y,z$ for Cartesian, $r,z$ for cylindrical, and $r$ for spherical). 
For tests with oblique beams, the beam width tends to expand during propagation due to numerical diffusion. We present some representative slices in Fig. \ref{fig:streaming}. The results shown in the figure are obtained with piecewise linear reconstruction scheme, which is found to significantly reduce beam width expansion (the beam width is $\sim 50\%$ smaller than with donor cell reconstruction). In the cylindrical coordinate test, the beam propagates in the $y=8.66$ plane. Since we use a periodic boundary condition for $z$, the beam crosses the $z$ boundaries several times, maintaining a well-defined $45^\circ$ angle with the $x$ and $z$ axes. In the spherical coordinate test, the beam is directed toward the pole to assess the performance around the singular region of the coordinate system. As observed from the $z=42.4$ slice, the code effectively maintains the rectilinear propagation of the beam,
which propagates smoothly through the pole. 

\begin{table}
    \centering
    \begin{tabular}{cccc}
        \toprule
        coordinate system & Cartesian $(x,y,z)$ & cylindrical $(r,\phi,z)$ & spherical $(r,\theta,\varphi)$ \\ \midrule
        domain range & $(0,5),(0,5),(0,5)$ & $(10,50),(0,0.4\pi),(-5,5)$ & $(35,50),(0,\pi/4),(0,2\pi)$ \\
        resolution & $300\times 300 \times 300$ & $320\times 240 \times 50$ & $80\times 80 \times 500$ \\
        injection location & $\begin{cases}0.3<y<0.44 \\ 0.3<z<0.44\end{cases}$ &  $\begin{cases}4.5<x<5.5 \\ -0.5<z<0.5\end{cases}$ & $\begin{cases} 26<\sqrt{x^2+y^2}<27 \\ 0.3<\varphi<0.4 \end{cases}$ \\ 
        beam direction $\hat n$ & $({\sqrt{3}}/{3},{\sqrt{3}}/{3},{\sqrt{3}/}{3})$ & $(1/\sqrt{2},0,1/\sqrt{2})$ & $(-\cos0.35, -\sin0.35, 0)$ \\
        \bottomrule
    \end{tabular}
    \caption{The Simulation Setups of the Free-streaming Beam Tests. We use Cartesian coordinates to describe the injection location and the beam direction. The Cartesian coordinates are defined as $(x,y,z)=(r\cos\phi,r\sin\phi,z)$ for the cylindrical coordinate and $(x,y,z)=(r\sin\theta\cos\varphi, r\sin\theta\sin\varphi, r\cos\theta)$ for the spherical coordinate. }
    \label{tab:beam}
\end{table}

\subsection{Cooling Test} 
To validate the accuracy, convergence, and energy conservation of our implicit source term integration algorithm, we perform a test for radiation-matter coupling. For all cases, we assume the gas to be ideal gas. Initially, both the gas and the radiation are uniform and static, but with different temperatures.
As a result, 
the problem is thus reduced to a zero-dimension energy exchange problem, governed by the following equations
\begin{equation}
\left\lbrace \begin{aligned}
    \frac{1}{c}\rho \partial_t\varepsilon &=\sigma_0(E-aT^4), \\
    \frac{1}{\hat c}\partial_t E&=-\sigma_0(E-aT^4).
\end{aligned}\right.
\end{equation} 

We have also derived an analytical result for the time evolution of the gas specific energy $\varepsilon(t)$ and radiation energy density $E(t)$ (see Appendix \ref{sec:coolingfunction}) as the reference solution. Unlike previous studies (\citealt{Turner_2001, MelonFuksman2019}) that fix the radiation energy, we allow both gas and radiation energies to co-evolve. We have conducted a series of tests, with the same gas density $\rho=10^{-10} {\mathrm{g/cm^3}}$, absorption coefficient $\sigma_0=3.1\times10^{-8}{\mathrm{cm}^{-1}}$, molecular weight $\mu_g=0.1$
, and the adiabatic index $\gamma=1.4$. We set the scattering opacity to zero as it is irrelevant to the evolution. To test the algorithm in a comprehensive way, we adopted two values of equilibrium temperature $T_{\mathrm{eq},1}=4789.91{\mathrm{K}}$ and $T_{\mathrm{eq},2}=47899.1{\mathrm{K}}$, such that both gas-dominated (lower-temperature) equilibrium and radiation-dominated (high-temperature) equilibrium cases were covered. For each $T_{\mathrm{eq},i}(i=1,2)$, we chose two initial gas temperatures $T_{\mathrm{ini},iH},T_{\mathrm{ini},iL}$, higher and lower than the equilibrium temperature, respectively. The selected initial gas temperatures are listed in Tab. \ref{tab:cooling}, while the initial radiation energy density $E_{\mathrm{ini}}$ is set according to the conservation law $E_{\mathrm{ini}}+({\hat c}/{c}){\rho R_g T_{\mathrm{ini}}}/(\gamma-1)=aT_{\mathrm{eq}}^4+({\hat c}/{c}){\rho R_g T_{\mathrm{eq}}}/(\gamma-1)$. 
We tested four reduced speed of light ratios ${\hat{c}}/{c}\in\{1,10^{-1},10^{-2},10^{-3}\}$, which cover the commonly used range. Since the problem is time-dependent non-steady-state problem, different choices of $\hat{c}$ can have an impact on the relaxation processes. As explained in Appendix \ref{sec:coolingfunction}, the magnitude of deviations caused by the reduced speed of light depend on the dimensionless parameter $\beta_c\coloneqq{a(\gamma-1)T_{\mathrm{eq}}^3}/{\rho R}$, which quantifies the ratio between the radiation pressure and the gas pressure at equilibrium. When $\beta_c\ll1$, the system is dominated by the gas; conversely, when $\beta_c\gg1$, the radiation takes over. 
It should be noted that the four selected combinations of parameters include cases from gas-dominated to gas-dominated (column $T_{\mathrm{ini},1H}$), radiation-dominated to gas-dominated (column $T_{\mathrm{ini},1L}$), gas-dominated to radiation-dominated (column $T_{\mathrm{ini},2H}$),  and radiation-dominated to radiation-dominated (column $T_{\mathrm{ini},2L}$). In practical scenarios where both heating and cooling are present, the steady-state solution remains valid even with a reduced speed of light.

\begin{figure}[htbp]
    \centering
    \includegraphics[width=0.98\linewidth]{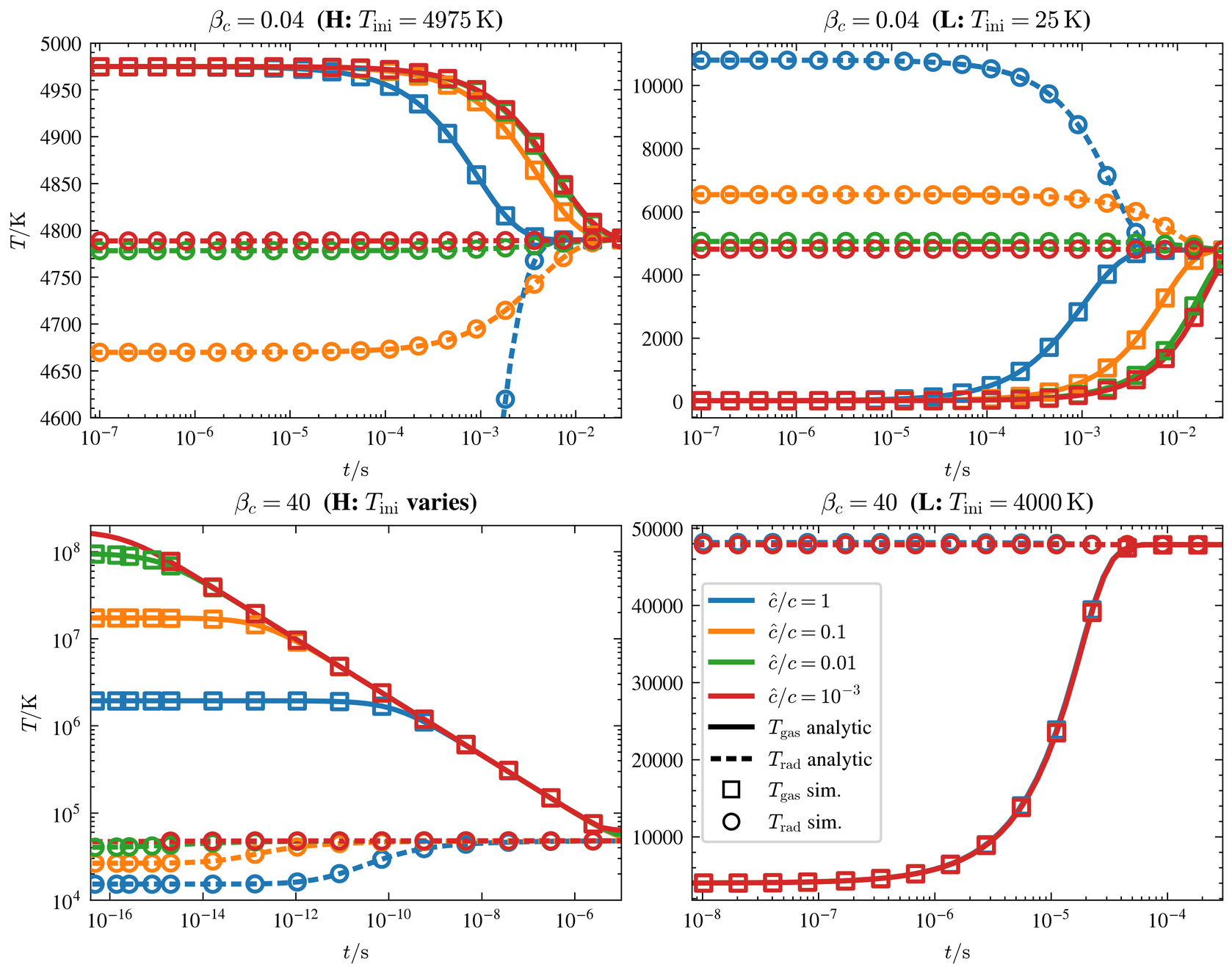}
    \caption{Evolution of gas and radiation temperatures in cooling tests. The blue, orange, green, and red lines correspond to $\hat{c}/c = 1, 0.1, 0.01$, and $10^{-3}$, respectively. Solid lines represent the analytical solutions for gas temperature, while dashed lines denote those for radiation. Squares and circles indicate the gas and radiation temperatures obtained from simulations, respectively. The top two panels correspond to $\beta_c = 0.04$, and the bottom two to $\beta_c = 40$. The left two panels correspond to initial conditions with a high gas temperature, while the right two correspond to those with a low gas temperature.}
    \label{fig:coolings}
\end{figure}

The results are presented in Fig. \ref{fig:coolings}. 
For the bottom-left case where the relaxation time is especially short, we
gradually increase the CFL number to cover data points over a wide range of time snapshots. We see that the numerical results are in excellent agreement with the analytical solutions.

\begin{table}
    \centering
    \begin{tabular}{ccccc}
        \toprule
        $\hat c/c$ & $T_{\mathrm{ini},1H}(\mathrm{K})$  & $T_{\mathrm{ini},1L}(\mathrm{K})$ & $T_{\mathrm{ini},2H}(\mathrm{K})$ & $T_{\mathrm{ini},2L}(\mathrm{K})$ \\
        \midrule
        1 & 4975 & 25 & 1944230 & 4000\\
        0.1 & 4975 & 25 & 17406200 & 4000\\
        0.01 & 4975 & 25 & 95340500 & 4000\\
        0.001 & 4975 & 25 & 172598000 & 4000\\
        \bottomrule
    \end{tabular}
    \caption{Initial Gas Temperatures for Cooling Tests. H and L Denote the Initial Conditions with High and Low Gas Temperatures, Respectively. The 1 and 2 refer to different equilibrium temperatures, which are $T_{\mathrm{eq},1}$ and $T_{\mathrm{eq},2}$.}
    \label{tab:cooling}
\end{table}

\subsection{Shadowing}
\begin{figure}[ht]
    \centering
    \includegraphics[width=0.99\linewidth]{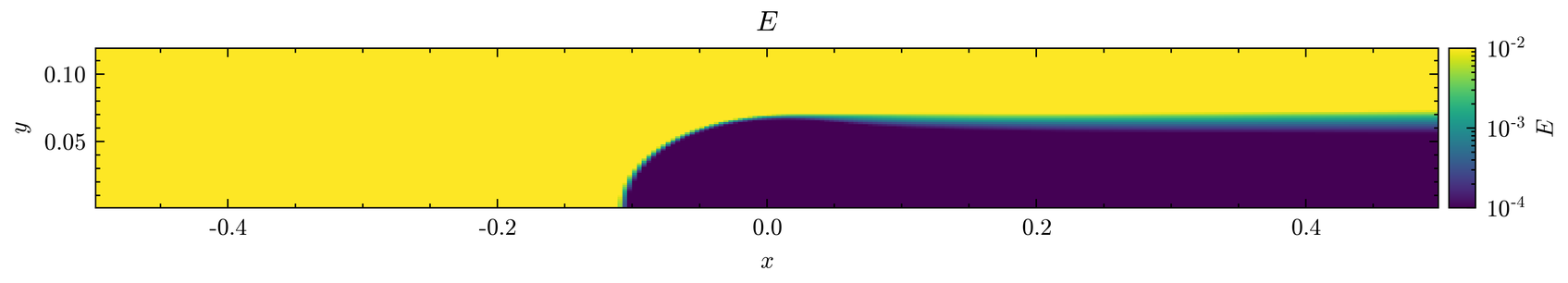}
    \caption{ Steady-state radiation energy density distribution from the shadow test. The optically thick ellipsoidal obstacle blocks the radiation beam incident from the left boundary, producing a sharp shadow downstream. }
    \label{fig:shadow}
\end{figure}

A key advantage of the M1 method over the FLD method is its capability to 
cast shadows.
Here, we perform the shadow test proposed in \cite{Hayes_2003}, where an optically thick ellipsoidal obstacle casts a shadow on an optically thin background. In our test, the density distribution is fixed as
\begin{equation}
    \rho=\rho_0+\frac{\rho_1-\rho_0}{1+\exp[10({x^2}/{x_0^2}+{y^2}/{y_0^2}-1)]},
\end{equation}
where $\rho_0=10^{-3}{\rm g/cm^3}$ and $\rho_1=1.0 {\rm g/cm^3}$ are the optically thin and optically thick densities; $x_0=0.1{\mathrm{cm}}$ and $y_0=0.06{\mathrm{cm}}$ are the semi-major and  semi-minor axes of the ellipsoid. The computational domain is $[-0.5,0.5]\times[0,0.12]\mathrm{cm}$ with a resolution of $280\times120$. The initial state is isothermal, with both the gas and the radiation having a temperature of $T_0=290{\mathrm{K}}$.
We inject radiation with a temperature of $T_{\mathrm{rad}}=6T_0$ and $f=1$ from the left boundary.
While the system is not in equilibrium, gas motion is negligible during the test owing to the sufficiently short light-crossing time. Following \cite{Skinner2013ATR}, we prescribe the absorption opacity as
\begin{equation}
    \kappa(T,\rho) = \kappa_0   \left(\frac{T}{T_0}\right)^{-3.5}\left(\frac{\rho}{\rho_0}\right),
\end{equation}
where $\kappa_0=100 {\mathrm{cm}^2/g}$ is a constant. 
Fig. \ref{fig:shadow} shows the radiation energy density distribution at steady state. As expected, the optically thick ellipsoidal obstacle effectively blocks the incident radiation, generating a sharp shadow in the downstream region. The radiation energy density inside the shadowed region is $\sim 6.5\times10^{-4}$ of that in the illuminated region. This value is slightly above the initial value, $\sim 5.3\times10^{-5}$, which is due to the weak diffusion of energy into the shadowed region.
The shadow rim is blurred only over a range of $10-11$ cells due to numerical dissipation, a result comparable to or slightly better than that obtained in \citet{Skinner2013ATR}. This result 
again validates that our code well preserves the directional information of free-streaming photons.

\subsection{Radiation Shock}

Now we proceed to validate the code's robustness in capturing
nonlinear RHD dynamics.
We adopt the radiation shock test configurations outlined in \cite{Gonzalez2007}, which serves as a comprehensive validation for hydro-radiation coupled systems. 

We use a 1D computational domain with length $L=7\times10^{10} ~{\mathrm{cm}}$ discretized into 2048 cells. The gas is initialized with a uniform velocity traveling to the left, and upon impacting the reflecting left boundary, a shock is generated, with the shock front propagating rightward.
The upstream region forms a precursor due to radiative diffusion, with temperature immediate upstream to the shock heated to $T^-$, with immediate shock downstream temperature (peak temperature) being $T^+$. The equilibrium temperature at far downstream is lowered to $T_2$ due to radiative cooling. For sufficiently strong shocks with shock speed exceeding a critical speed $v_{\rm crit}$, the radiative energy flux from the shock strongly heats the shock upstream so that $T^-=T_2$. This is known as supercritical shock, characterized by a sharp temperature peak at the shock front known as the ``Zel'dovich spike'', whereas in subcritical shocks, the downstream temperature gradually decreases from $T^+$ to $T_2$.
We choose initial gas velocities of $v_0=-6 ~{\mathrm{km/s}}$ and $v_0=-20 ~{\mathrm{km/s}}$,
corresponding to subcritical and supercritical cases, respectively. In our tests, we set the gas density to be $7.78\times10^{-10} ~{\mathrm{g/cm^3}}$, the adiabatic index $\gamma=1.4$, and the initial temperature of both the gas and radiation is $10~\mathrm{K}$. The absorption coefficient is specified as $\sigma_0=3.1\times10^{-10} ~{\mathrm{cm}^{-1}}$ 
, with the scattering opacity set to 0.

\begin{figure}[htbp]
  \centering
  \begin{subfigure}[b]{0.49\textwidth}
    \includegraphics[width=0.98\linewidth]{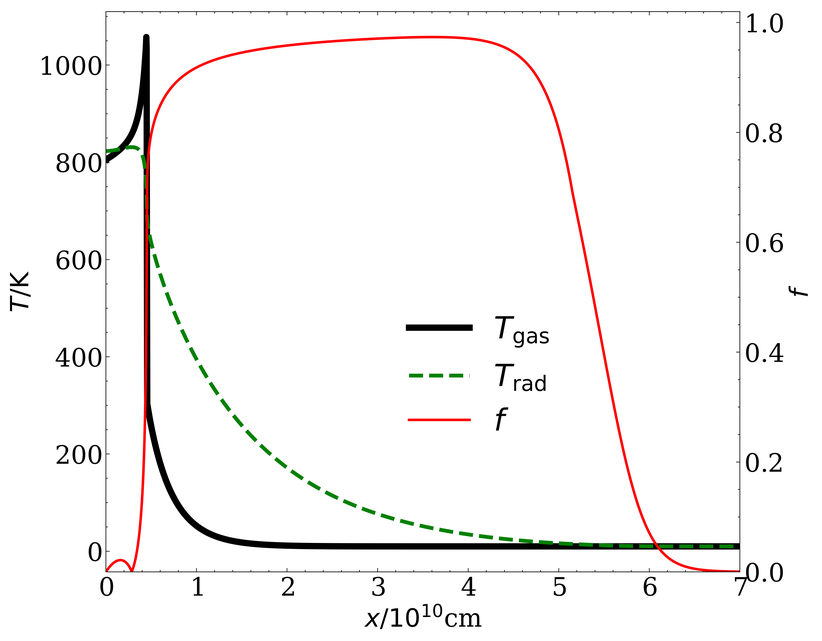}
  \end{subfigure}
  \begin{subfigure}[b]{0.49\textwidth}
    \includegraphics[width=0.98\linewidth]{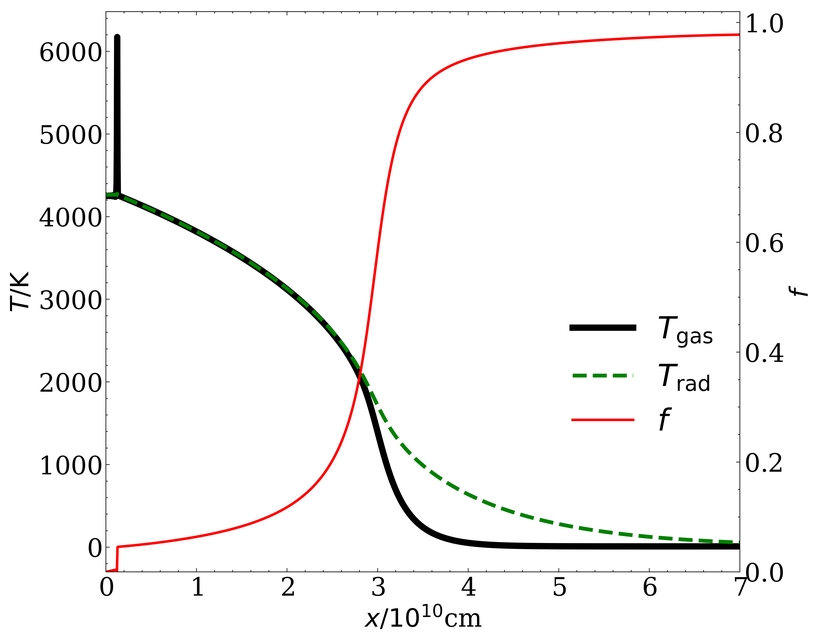}
  \end{subfigure}
  \caption{Results of the radiation shock tests. Left panel: Subcritical shock results at $t=38000{\mathrm{s}}$; Right panel: Supercritical shock results at $t=7500{\mathrm{s}}$. Solid black line: Gas temperature (note the Zel'dovich spike near the shock front in the supercritical case); Green dashed line: Radiation temperature; Red solid line: Eddington factor.}
  \label{fig:shocking}
\end{figure}

The results at $t=7500\,\text{s}$ and $t=38000\,\text{s}$ for the supercritical and subcritical tests, respectively, are shown in Fig. \ref{fig:shocking}. To verify the results, we measured the temperatures at several points: the gas temperatures on both sides of the shock front ($T_+$ and $T_-$) and the gas temperature in the far post-shock region ($T_2$), where the supercritical case, $T_2 = T_-$. The results are listed in Table \ref{tab:shock}. Compared with the findings in \cite{MelonFuksman2021}, our results exhibit a maximum deviation of 4$\%$, which we consider sufficient to validate the correctness and consistency of the code.

\begin{table}
    \centering
    \begin{tabular}{cccc}
        \toprule
         & $T_+(\mathrm{K})$ & $T_-(\mathrm{K})$ & $T_2(\mathrm{K})$ \\
        \midrule
        our result (subcritical) & 1057.7 & 303.1 & 807.6\\
        analytical (subcritical) & 1075 & 315 & 865\\
        \midrule
        our result (supercritical) & 6173.3 & 4257.1 & 4257.1\\
        {\cite{MelonFuksman2021}} (supercritical) & 6140 & 4260 & 4260\\
        \bottomrule
    \end{tabular}
    \caption{Three Characteristic temperatures obtained from subcritical simulations, where $T_\pm$ denote the upstream and downstream temperatures of the shock front, and $T_2$ denotes the temperature in the post-shock region. The approximate analytical estimates for subcritical shock characteristic temperatures are from \cite{Mihalas1984}.}
    \label{tab:shock}
\end{table}

\subsection{Irradiated Disk}
\label{sec:irrdisk}
One of the main target applications of our radiation module is to study the gas dynamics of protoplanetary disks, where the primary heating source is stellar irradiation. To this end, 
we perform two test simulations of an irradiated disk:
a local 1D simulation designed to compare the vertical temperature profile with 
theoretical predictions 
\citep{ShojiMori2019}, and
a global simulation in spherical coordinates, serving as a test for the curvilinear coordinate system.

\subsubsection{Local Test}
In the local test, we consider a Cartesian 3D box of $[-0.1 H, 0.1 H] \times [-0.2 H, 0.2 H] \times [-6 H, 6 H]$ in ($x, y, z$), containing static gas with a density profile given by
\begin{equation}
    \rho(z) = \rho_0 \exp\left(-\frac{z^2}{2H^2}\right),
\end{equation}
where $\rho_0=2.04\times10^{-9} {\rm g/cm^3}$ is the midplane density, and $H = 3.32 \times 10^{11} \, \text{cm}$ denotes the gas scale height. The $z$-axis is oriented perpendicular to the disk surface, while the system remains uniform in the $x-y$ plane. The resolution of the simulation is $4\times4\times 384$.  Irradiation heating from the star is incorporated as a source term $q$ in the gas energy equation, with the expression
\begin{equation}
    q = F_{\odot} \kappa \rho \left[
    \exp\left(-\frac{1}{\mu_i} \int_{-\infty}^{z} \kappa \rho \mathrm{d}z\right) +
    \exp\left(-\frac{1}{\mu_i} \int_{z}^{+\infty} \kappa \rho \mathrm{d}z\right)
    \right],
\end{equation}
where $F_{\odot} = 1.368 \times 10^6 \, \mathrm{erg/(cm^2\cdot s)}$ is the stellar radiation flux, corresponding to solar irradiation at 1AU. The previous parameters in this subsection are from the Minimum Mass Solar Nebula (MMSN, \citealt{1977MNRAS.180...57W,1981PThPS..70...35H}) model at 1AU, and we follow \citet{ShojiMori2019} for the value of absorption opacity $\kappa = 5 \, \text{cm}^2/\text{g}$ for both irradiation and thermal emission, the scattering opacity $\chi=1 \, \text{cm}^2/\text{g}$, and cosine of the angle between the incident irradiation flux and the normal of the disk surface $\mu_i = 0.03$.
Periodic boundary conditions are applied in the $x$- and $y$-directions (the horizontal plane). For the $z$-direction, 
the boundary condition should be implemented to allow energy to flow out of the system freely without introducing numerical artifacts.
Considering that the direction of photons after last scattering cannot be strictly pointed vertically, we chose to set the Eddington factor $f$ at the $z$-boundaries as $f_B = {2\sqrt{3}}/{5}$; the rationale for this value is detailed in Appendix \ref{sec:phi}.

\begin{figure}[ht]
    \centering
    \includegraphics[width=0.8\linewidth]{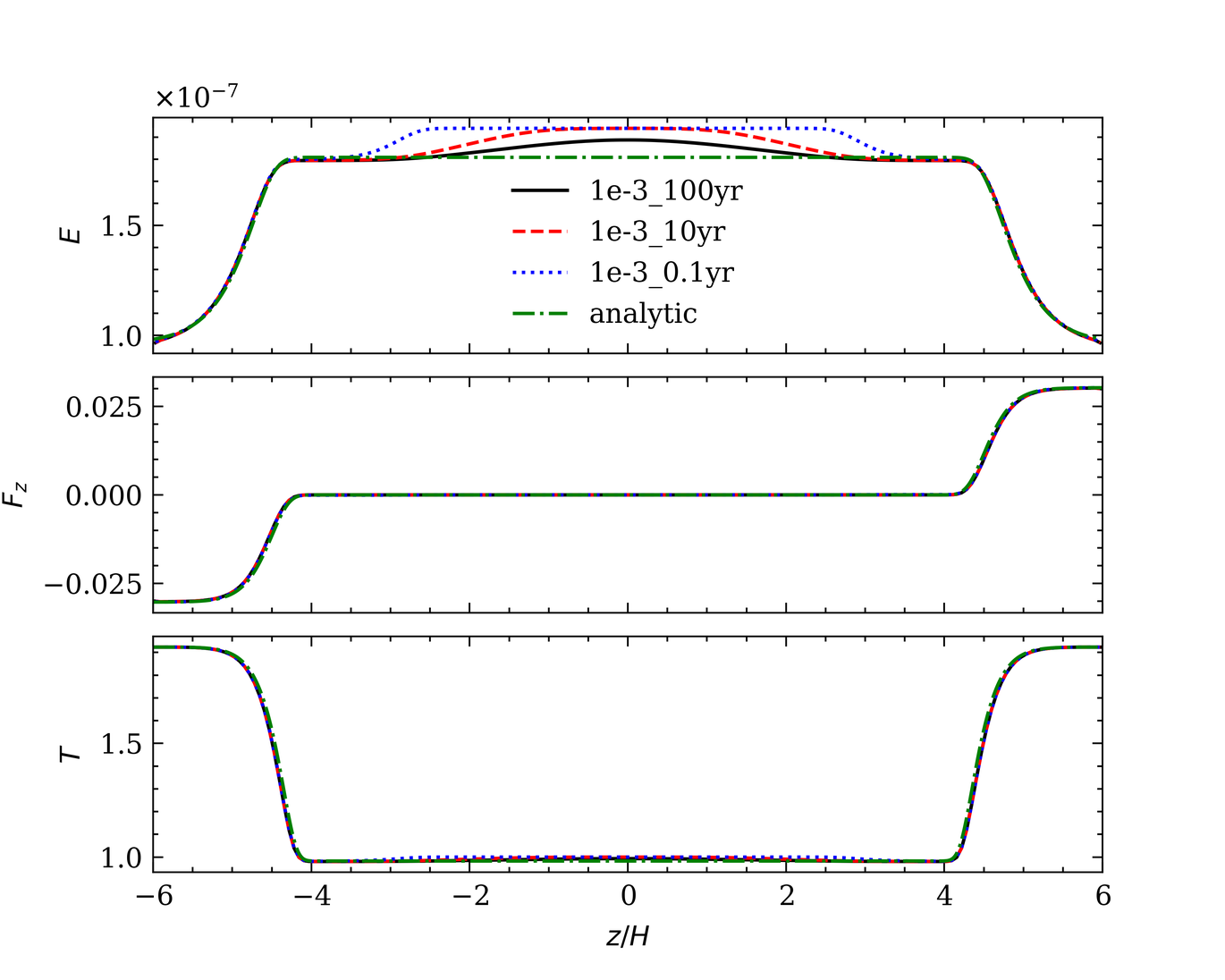}
    \caption{The profile of radiation energy density $E$, radiation flux $F$, and gas temperature $T$ with vertical coordinate $z$. The black and red lines represent different time, while the 1e-3 means the reduced speed of light is set as $\hat{c}/c=10^{-3}$, while the blue dotted line denotes the theoretical prediction.}
    \label{fig:T_prof_1d}
\end{figure}

The steady-state temperature profile is expected to exhibit a nearly isothermal, hot atmosphere, and a nearly isothermal, cold midplane region, separated by a transition zone with a steep temperature gradient \citet{ShojiMori2019}. The temperature transition zone marks the layer which absorbs most of the irradiation. We start the simulation with an isothermal state, and let it evolve for 100 yr. In Fig. \ref{fig:T_prof_1d} we plot the radiation energy density, radiation flux, and temperature profiles with $z$ obtained at $t\in \lbrace 0.1,10,100\rbrace \mathrm{yr}$, and compared the results with the steady-state analytical solution obtained by the 1D model in \citet{ShojiMori2019} (see Appendix \ref{appendixF}). It is clear that the disk relaxes toward an equilibrium state with isothermal midplane. While the disk atmosphere quickly approaches the equilibrium state within $0.1\mathrm{yr}$, the midplane has a far longer thermal relaxation timescale. From the result, we infer the thermal relaxation time for the midplane to be around $100\mathrm{yr}$. Theoretically, the disk is optically thick, and energy is transported in a diffusive manner, with a characteristic cooling timescale over distance $H$ of $\tau \sim 3\kappa\rho_0 H^2E_g/16\pi^2 cE \approx 10^2\mathrm{yr}$, where $E_g$ is the gas internal energy density. This estimation agrees with our simulation result. 

\subsubsection{Global Test}

In the global test, we follow \cite{fuksman2022no} to conduct a 2D axisymmetric simulation of an irradiated disk in spherical-polar coordinates, with irradiation heating computed via a radial ray-tracing method: at each step, we integrate from the inner-$r$ boundary to each cell and calculate the heating rate using the difference in the radial irradiation flux. 
The simulation domain spans $r \in [0.4, 100] \, \mathrm{AU}$ and $\theta \in [\pi/2 - 0.3, \pi/2 + 0.3]$, with a resolution of $N_r \times N_\theta = 512 \times 200$. The grid is logarithm-linear in $r$ and uniform in $\theta$ to maintain a consistent cell aspect ratio. 
The disk was initialized with a vertically isothermal hydrodynamic
state, prescribed by the midplane temperature slope $q$ and midplane density slope $p$. In cylindrical coordinates $(R,Z)=(r\sin\theta,r\cos\theta)$, the midplane density is $\rho_{\mathrm{mid}}(R)=\rho_0(R/R_0)^p$, and the temperature is $T(R)=T_0(R/R_0)^q$. As a result, the dust aspect ratio scales as $(H/R)=(H/R)_0(R/R_0)^{(q+1)/2}$. The initial density and angular velocity profiles are then given by
\begin{equation}\label{eq:denspro}
\begin{aligned}
    \rho(R,Z) &= \rho_{\mathrm{mid}}(R)\exp\left[\frac{R^2}{H^2}\left(\frac{R}{\sqrt{R^2-Z^2}}-1\right)\right], \\
    \Omega(R,Z) &= \Omega_0\left(\frac{R}{R_0}\right)^{-3/2}\left[(p+q)\frac{H^2}{R^2}+1+q-\frac{qR}{\sqrt{R^2+Z^2}}\right]^{1/2},
\end{aligned}
\end{equation}
in order to satisfy the force balance, where $\Omega_0$ is the orbital angular velocity at $R_0$.

We initialize the simulation with a reference radius $R_0=1\mathrm{AU}$, $q = -0.5$, and $p = -1.75$. The reference density is $\rho_0 = 10^{-10} \, \mathrm{g/cm^3}$, and the reference disk aspect ratio is $(H/R)_0 = 2.24 \times 10^{-2}$. A star with solar mass and luminosity is positioned at the center of the system, and an opacity $\kappa_{\mathrm{irr}}=5\mathrm{cm^2/g}$ is used for the ray-traced irradiation heating. 
In the simulation, the gas opacity for thermal emission was retrieved from an opacity table \citep{semenov2003rosseland}, which depends on local temperature and pressure. The original table assumes a dust-to-gas ratio of $10^{-2}$; we multiplied the opacity values by a factor of $0.1$ to match the target dust-to-gas ratio of $10^{-3}$. This linear scaling is an approximation, and its main limitation lies near the dust sublimation front ($T \gtrsim 1500$ K, $r \lesssim 5$ AU), where the transition from dust-dominated to gas-dominated opacity may not be accurately captured. The reduced speed of light is set to $\hat{c}/c = 10^{-4}$. We note that this test is designed to obtain a steady-state solution, in which all time-derivative terms vanish; the reduced speed of light $\hat{c}$ therefore drops out of the governing equations, and the steady state is, by construction, independent of the choice of $\hat{c}$.

\begin{figure}[ht]
    \centering
    \includegraphics[width=0.9\linewidth]{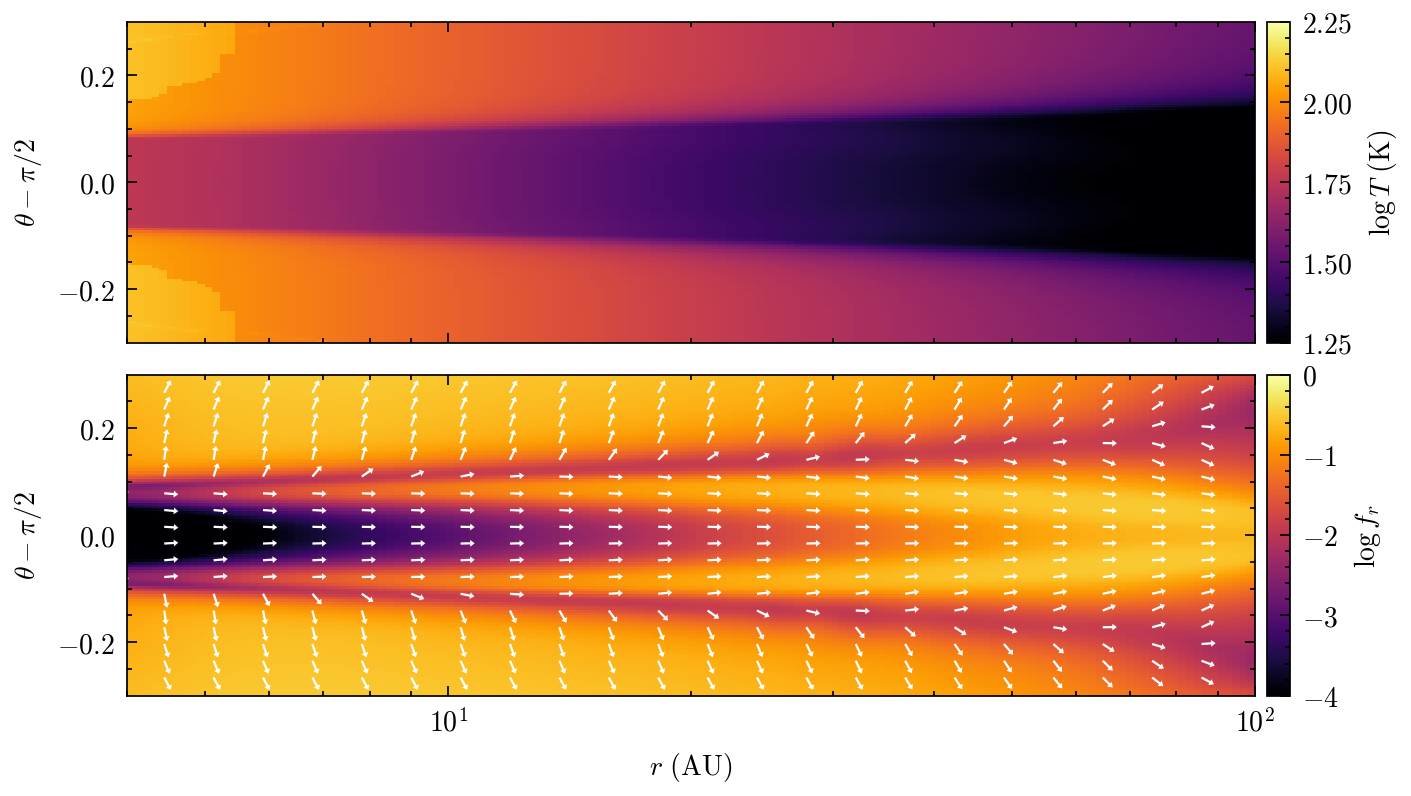}
    \caption{The steady state from simulation for an irradiated PPD in 2D spherical coordinates $(r,\theta)$. Shown are the distributions of the gas temperature $T$ and the Eddington factor $f$. Arrows indicating the direction of the poloidal component of the radiation flux $(F_r ,F_\theta)$ are also plotted in the bottom panel.}
    \label{fig:globaldisk}
\end{figure}

A tricky problem in such simulations is the boundary conditions. We have to use the optical depth contributed by the disk inside the inner-$r$ boundary (the inner optical depth) as an initial condition for the ray-tracing. When the inner optical depth is adjusted according to the density distribution at the inner boundary, heating the inner rim of the disk causes the density to drop, which in turn reduces the inner optical depth. This leads to even more irradiation heating, making the inner boundary sensitive to disturbances. Additionally, in the global test, the density of the disk atmosphere can drop below the density floor, resulting in artifacts. Therefore, we adopt a fixed boundary condition and a damping region near the inner boundary ($r<0.6\mathrm{AU}$) and in the disk atmosphere region ($|\theta-\pi/2|>0.05+0.1\log (r/\mathrm{AU})$), following \cite{fuksman2022no}. This damping treatment is acceptable for our purpose, which is to obtain a steady-state RHD solution as a basic validation of the module in curvilinear coordinates.
The inner optical depth was fixed as the value predicted if the initial density distribution was extended to $r=0.2\mathrm{AU}$. The hydrodynamic variables were fixed at their initial values, while an outflow condition was used for the radiation variables at the inner-$r$ boundary. For the outer-$r$ boundary, an outflow condition was used for all variables. Inside the damping region, a damping timescale $\tau_{\mathrm{damp}}=0.1/\Omega_K$ was applied to the gas temperature, where $\Omega_K$ is the local Keplerian angular velocity. To mimic pressure balance at the $\theta$ boundaries, temperatures were copied from adjacent cells, while the density was extrapolated according to equation \eqref{eq:denspro} with the equivalent $H=c_s(R/R_0)^{-3/2}/\Omega_0$, where $c_s$ is the local sound speed. We note that this $\theta$-boundary prescription is not strictly energy-conserving: the copied temperature and the extrapolated density do not guarantee a vanishing net energy flux through the $\theta$ boundaries. Nevertheless, since the disk is nearly vertically isothermal in both the midplane and the atmosphere, the net radiative and advective fluxes crossing the $\theta$ boundaries remain negligible in the steady state, and the prescription is adequate for the present purpose, which is a code-validation benchmark in curvilinear coordinates rather than a physically self-consistent disk model.

After 150 orbits at 1 AU, a steady state is largely established in the region $r\in[3,60]~\mathrm{AU}$. As observed from the distribution of temperature $T$ and the Eddington factor $f$ in Fig. \ref{fig:globaldisk}, our test reproduced the results obtained in \cite{fuksman2022no}: no irradiation instability (\citealt{IrrInsta2,IrrInsta1}) was observed in the bulk disk region when the inner boundary was artificially stabilized via a damping zone. The midplane region was colder and nearly vertically isothermal; the upper atmosphere was significantly hotter and nearly vertically isothermal as well. In the midplane region, the thermal emission flux was directed in the radial direction, with $f\ll 1$. In contrast, in the atmosphere, $f$ increases significantly and the flux was nearly in the $\theta$ direction, 
perpendicular to the disk plane. The transition happened around $\theta-\pi/2=\pm 0.1$, approximately where the disk becomes optically thick to irradiation. The Eddington factor remains smaller than $f_B=2\sqrt{3}/5$ in the global test. We note that the jump in the temperature distribution around $T=100~\mathrm{K}$ was caused by the sublimation of volatile components in the dust and the resultant opacity drop (see Figure 2 of \citealt{semenov2003rosseland}). 

\begin{figure}[ht]
    \centering
    \includegraphics[width=0.8\linewidth]{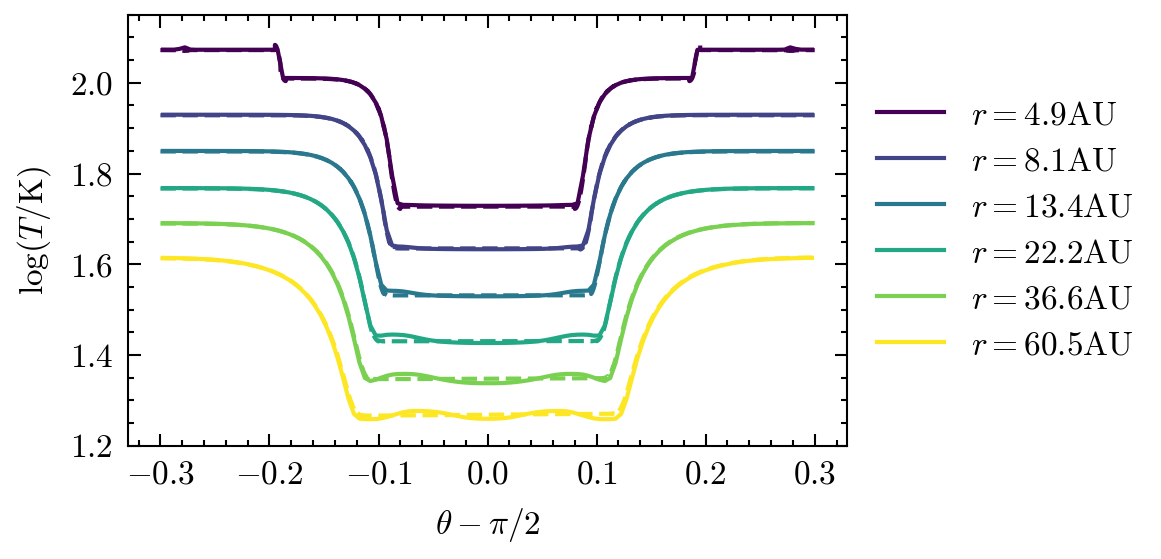}
    \caption{The temperature profile in the steady state, with a dust-to-gas ratio of $10^{-3}$. Slices at $r=[4.9, 8.1, 13.4, 22.2, 36.6, 60.5]\mathrm{AU}$ are shown. The solid lines represent the profiles obtained from simulation, while the dashed lines correspond to those calculated with irradiation heating distribution. The profile exhibits a jump around $T=100~\mathrm{K}$, caused by dust sublimation and the resultant opacity drop. The midplane region (near $\theta=\pi/2$) is colder and nearly vertically isothermal, while the upper atmosphere (with $|\theta-\pi/2|$ larger) is significantly hotter and also nearly vertically isothermal, with the transition occurring around $\theta-\pi/2=\pm 0.1$.}
    \label{fig:Tlineprofile}
\end{figure}

More precisely, we measure the vertical temperature profiles at selected radii and compare our results with those from
\cite{fuksman2022no}, as presented in Fig. \ref{fig:Tlineprofile}. Consistent with expectations, the gas temperature decreases with increasing radius. The 
temperature structures are largely vertically isothermal
in both the midplane and atmospheric regions, with a transition zone between them. Our results show slight discrepancies from those of \cite{fuksman2022no} in the inner disk region, which are presumably due to the adoption of different opacity models. 
Also shown in dashed lines are the temperature profiles derived via a 1D 
steady-state solution by \cite{ShojiMori2019}, where
the density, opacity, and irradiation heating are obtained from our simulations rather than prescribed functions. 
The theoretical results are generally consistent with the simulation-derived profiles, albeit with minor deviations in the midplane of the innermost region and beneath the disk surface at the outer region.
The temperature deviations at larger radii can be ascribed to the presence of a layer with significant radial flux beneath the disk surface, which is not included in the 1D model of \cite{ShojiMori2019}. The results show good performance of our radiation module in curvilinear coordinates.

\section{Summary}

In this work, we have developed an M1 radiation transport module for the Athena++ MHD code. 
The highlights of our work are summarized as follows:

(i) We have incorporated IMEX-type time integrators, together with HLL and HLLC Riemann solvers for radiation transport,
and users are free to specify absorption and scattering opacities. The radiation module is compatible with Cartesian, cylindrical, and spherical coordinate systems, enhancing its applicability across diverse astrophysical simulations.

(ii) We propose a forward-backward Lorentz transformation subcycling method to integrate the radiation-matter coupling term
in the comoving frame. This approach allows us to solve radiation-matter coupling in both energy and momentum in a fully implicit manner while preserving Galilean invariance for non-relativistic MHD.

(iii) We have validated the module through an extensive suite of benchmark tests.
In particular, our module accurately reproduced the temperature structure and dynamics for an irradiated protoplanetary disk.

(iv) We have presented the analytical solution to the cooling test problem and an optimal choice of Eddington factor for the radiation outflow boundary condition for disk simulations.

Overall, our work complements the existing full radiation transport module of \cite{JiangIntensity} and serves as a robust but more light-weight module for radiation transport\footnote{The code is publicly available at https://github.com/1033826872/AthenaPlusPlusWithM1RadiationPublic}. Combined with a rich set of other physical modules in Athena++, it will enable  radiation hydrodynamic and MHD simulations over a wide range of astrophysical problems.
The module's architecture is also designed to enable straightforward
extensions to (frequency-dependent) multi-group radiation transport, which is planned in the future.

\begin{acknowledgements}
We thank Zhuo Chen, Chongchong He, and Shoji Mori for enlightening discussions. This work is supported by the National Science Foundation of China under grants No. 12325304, 12233004, and 12342501.
\end{acknowledgements}

\appendix 
\section{Special Treatment for Radiation Signal Speeds}
\label{sec:csig}
As pointed out in the main text, when the Eddington factor $f\approx 1$, Equation \eqref{equ:v13}, which is used to compute the signal speeds in the radiation subsystem, can be subject to numerical issues. To examine this problem in a straightforward manner, we define $\delta\coloneqq1-f^2$ and rewrite Eq. \eqref{equ:v13} in terms of $\delta$ as
\begin{equation}
    \frac{\eta_{i1,i3}}{c}=\frac{1}{\sqrt{4-3f^2}}\left(f_i\pm\sqrt{\frac{2}{3}\left(1+3\delta-\sqrt{1+3\delta}\right)-2f_i^2\frac{\delta}{1+\delta+\sqrt{1+3\delta}}}\right),
\end{equation}
where $f_i\coloneqq F_i/cE$ is the Eddington factor defined for the three components of $\vec{F}$. 
As can be seen from this expression, the term under the square root approaches $0^+-0^+$ as $\delta\to 0^+$. To avoid possible negative values under the square root arising from round-off errors and improve computational efficiency, an approximate formula is adopted for sufficiently small $\delta$ (specified as $\delta<10^{-7}$). This approximation retains only the first-order term of $\delta$ in the Taylor expansion, given by
\begin{equation}
    \frac{\eta_{i1,i3}}{c}=\frac{1}{\sqrt{4-3f^2}}\left(f_i\pm\sqrt{\delta\left(1-\frac{f_i^2}{f^2}\right)}\right).
\end{equation}
Additionally, we enforce the condition $1-f_i^2/f^2>0$; if this quantity is negative, it is set to 0. These numerical treatments effectively eliminate numerical singularities and negative square-root errors in the calculation of radiation signal speeds.

\section{The Equations Needed for Source Terms}
\subsection{The Derivation of the Iteration Equation}
\label{sec:iterderive}
Equation \eqref{equ:iter} functions as the pivotal iteration equation in solving the stiff radiation-gas coupling source terms in the IMEX time integrator. Here we present its detailed derivation. 

The inverse of the Jacobian matrix can be obtained by inverting the matrix $J$ straightforwardly: 
\begin{equation}
    J^{-1}=\begin{pmatrix}
        \mathbb{K}^{-1} & 0 \\
        0 & \mathbb{K}^{-1}
    \end{pmatrix}\begin{pmatrix}-\hat{c}\Delta t\frac{\partial G^{\lambda}}{\partial \mathcal{R}}-\mathbb{I} && -c\Delta t\frac{\partial G^{\lambda}}{\partial \mathcal{R}} \\ 
        \hat{c}\Delta t\frac{\partial G^{\lambda}}{\partial \mathcal{H}} && 
        c\Delta t\frac{\partial G^{\lambda}}{\partial \mathcal{H}}-\mathbb{I}
    \end{pmatrix}, \quad \mathbb{K}^{-1} = \left(\mathbb{I}+\hat{c}\Delta t\frac{\partial G^{\lambda}}{\partial \mathcal{R}}-c\Delta t\frac{\partial G^{\lambda}}{\partial \mathcal{H}}\right)^{-1} \nonumber
\end{equation}

Since the final goal is to calculate $J^{-1}\mathbb{F}\left(\mathcal{H}^{[k]},\mathcal{R}^{[k]}\right)$, we first calculate the product of the second matrix of $J^{-1}$ and $\mathbb{F}\left(\mathcal{H}^{[k]},\mathcal{R}^{[k]}\right)$:
\begin{equation}
\begin{aligned}
    &\quad \begin{pmatrix}
        -\hat{c}\Delta t\frac{\partial G^{\lambda}}{\partial \mathcal{R}}-\mathbb{I} & -c\Delta t\frac{\partial G^{\lambda}}{\partial \mathcal{R}}\\ 
        \hat{c}\Delta t\frac{\partial G^{\lambda}}{\partial \mathcal{H}} &   
        c\Delta t\frac{\partial G^{\lambda}}{\partial \mathcal{H}}-\mathbb{I}
    \end{pmatrix}\mathbb{F}^{[k]} \\ 
    &=\begin{pmatrix}-\hat{c}\Delta t\frac{\partial G^{\lambda}}{\partial \mathcal{R}}-\mathbb{I} && -c\Delta t\frac{\partial G^{\lambda}}{\partial \mathcal{R}} \\ 
        \hat{c}\Delta t\frac{\partial G^{\lambda}}{\partial \mathcal{H}} && 
        c\Delta t\frac{\partial G^{\lambda}}{\partial \mathcal{H}}-\mathbb{I}
    \end{pmatrix}
    \left[\begin{pmatrix}
        \mathcal{H}^{\mathrm{ex}}\\ \mathcal{R}^{\mathrm{ex}}
    \end{pmatrix} + \Delta t \begin{pmatrix}
        cG^{\lambda}(\mathcal{H}^{[k]},\mathcal{R}^{[k]})\\ -\hat{c}G^{\lambda}(\mathcal{H}^{[k]},\mathcal{R}^{[k]})
    \end{pmatrix} - \begin{pmatrix}
        \mathcal{H}^{[k]}\\ \mathcal{R}^{[k]}
    \end{pmatrix}\right] \\
    &=\begin{pmatrix}-\hat{c}\Delta t\frac{\partial G^{\lambda}}{\partial \mathcal{R}}\mathcal{H}^{\mathrm{ex}}-\mathcal{H}^{\mathrm{ex}} -c\Delta t\frac{\partial G^{\lambda}}{\partial \mathcal{R}}\mathcal{R}^{\mathrm{ex}} \\ 
        \hat{c}\Delta t\frac{\partial G^{\lambda}}{\partial \mathcal{H}}\mathcal{H}^{\mathrm{ex}}+  
        c\Delta t\frac{\partial G^{\lambda}}{\partial \mathcal{H}}\mathcal{R}^{\mathrm{ex}}-\mathcal{R}^{\mathrm{ex}}
    \end{pmatrix}+\Delta t\begin{pmatrix}-\hat{c}\Delta t\frac{\partial G^{\lambda}}{\partial \mathcal{R}}cG^{\lambda}-cG^{\lambda}+c\Delta t\frac{\partial G^{\lambda}}{\partial \mathcal{R}}\hat{c}G^{\lambda} \\ 
        \hat{c}\Delta t\frac{\partial G^{\lambda}}{\partial \mathcal{H}}cG^{\lambda} 
        -c\Delta t\frac{\partial G^{\lambda}}{\partial \mathcal{H}}\hat{c}G^{\lambda}+\hat{c}G^{\lambda}
    \end{pmatrix} \\
    &\quad -\begin{pmatrix}-\hat{c}\Delta t\frac{\partial G^{\lambda}}{\partial \mathcal{R}}\mathcal{H}^{[k]}-\mathcal{H}^{[k]} -c\Delta t\frac{\partial G^{\lambda}}{\partial \mathcal{R}}\mathcal{R}^{[k]} \\ 
        \hat{c}\Delta t\frac{\partial G^{\lambda}}{\partial \mathcal{H}}\mathcal{H}^{[k]}+  
        c\Delta t\frac{\partial G^{\lambda}}{\partial \mathcal{H}}\mathcal{R}^{[k]}-\mathcal{R}^{[k]}
    \end{pmatrix}\\
    &=\begin{pmatrix}-\Delta t\frac{\partial G^{\lambda}}{\partial \mathcal{R}}\hat{c}\mathcal{P}^{\mathrm{ex}}-\mathcal{H}^{\mathrm{ex}} \\ 
        \Delta t\frac{\partial G^{\lambda}}{\partial \mathcal{H}}\hat{c}\mathcal{P}^{\mathrm{ex}}-\mathcal{R}^{\mathrm{ex}}
    \end{pmatrix}+\Delta t\begin{pmatrix}-cG^{\lambda} \\ 
        \hat{c}G^{\lambda}
    \end{pmatrix}-\begin{pmatrix}-\Delta t\frac{\partial G^{\lambda}}{\partial \mathcal{R}}\hat{c}\mathcal{P}^{\mathrm{ex}}-\mathcal{H}^{[k]} \\ 
        \Delta t\frac{\partial G^{\lambda}}{\partial \mathcal{H}}\hat{c}\mathcal{P}^{\mathrm{ex}}-\mathcal{R}^{[k]}
    \end{pmatrix} \\
    &=\begin{pmatrix}\mathcal{H}^{[k]}-\mathcal{H}^{\mathrm{ex}}-\Delta tcG^{\lambda} \\ 
        \mathcal{R}^{[k]}-\mathcal{R}^{\mathrm{ex}}+\Delta t\hat{c}G^{\lambda}
    \end{pmatrix}=\begin{pmatrix}-\frac{c}{\hat{c}}\left(\mathcal{R}^{[k]}-\mathcal{R}^{\mathrm{ex}}+\Delta t\hat{c}G^{\lambda}\right) \\ 
        \mathcal{R}^{[k]}-\mathcal{R}^{\mathrm{ex}}+\Delta t\hat{c}G^{\lambda}
    \end{pmatrix}.
\end{aligned}
\end{equation}
The final equality utilizes the condition $\mathcal{P}^{\mathrm{ex}} = \mathcal{P}^{[k]}$. Now, we can obtain
\begin{equation}
\begin{aligned}
    \mathbb{F}\left(\mathcal{H}^{[k]},\mathcal{R}^{[k]}\right) &= \begin{pmatrix}
        \mathbb{K}^{-1} & 0 \\
        0 & \mathbb{K}^{-1}
    \end{pmatrix}\begin{pmatrix}-\frac{c}{\hat{c}}\left(\mathcal{R}^{[k]}-\mathcal{R}^{\mathrm{ex}}+\Delta t\hat{c}G^{\lambda}\right) \\ 
        \mathcal{R}^{[k]}-\mathcal{R}^{\mathrm{ex}}+\Delta t\hat{c}G^{\lambda}
    \end{pmatrix} \\
    &= \begin{pmatrix}-\frac{c}{\hat{c}}\left(\mathbb{I}+\hat{c}\Delta t\frac{\partial G^{\lambda}}{\partial \mathcal{R}}-c\Delta t\frac{\partial G^{\lambda}}{\partial \mathcal{H}}\right)^{-1}\left(\mathcal{R}^{[k]}-\mathcal{R}^{\mathrm{ex}}+\Delta t\hat{c}G^{\lambda}\right) \\ 
        \left(\mathbb{I}+\hat{c}\Delta t\frac{\partial G^{\lambda}}{\partial \mathcal{R}}-c\Delta t\frac{\partial G^{\lambda}}{\partial \mathcal{H}}\right)^{-1}\left(\mathcal{R}^{[k]}-\mathcal{R}^{\mathrm{ex}}+\Delta t\hat{c}G^{\lambda}\right),
    \end{pmatrix}
\end{aligned}
\end{equation}
which appears in the iteration equation \eqref{equ:iter}.

\subsection{The Full Expressions of Source Terms and their Derivatives}
\label{sec:eqs}
In this section we derive the full expression of $G^\lambda$ and its derivatives, with the help of the results obtained before. 

It can be proved \citep{Mihalas1984} that the radiation energy-momentum tensor 
\begin{equation}
    \mathcal{R}^{\lambda\mu}=\begin{pmatrix}
        E & \vec{F}^{\top}/c \\ 
        \vec{F}/c &\mathbb{P}
    \end{pmatrix}
\end{equation} 
is a relativistically covariant tensor, with a corresponding Lorentz transformation
\begin{equation}
    \mathcal{R}^{\lambda\mu}={\Lambda_\alpha}^{\lambda}(-\vec \beta){\Lambda_\zeta}^{\mu}(-\vec \beta)\mathcal{R}^{\alpha\zeta}_0, 
\end{equation}
where
\begin{equation}
    {\Lambda_{\alpha}}^{\zeta}(\vec \beta)\coloneqq\begin{pmatrix}
        \Gamma(\beta) \quad&& -\Gamma(\beta)\vec{\beta}^{\top} \\
        -\Gamma(\beta)\vec{\beta} &&\mathbb{I}+(\Gamma(\beta)-1){\vec{\beta}\vec{\beta}^\top}/{\beta^2}
    \end{pmatrix}
\end{equation}
is the Lorentz matrix to a frame with a velocity $\vec v=\vec \beta/c$ relative to the original reference frame. It can be easily checked that
\begin{equation}
\label{eq:lminv}
    {\Lambda_{\alpha}}^{\zeta}(\vec \beta){\Lambda_{\zeta}}^{\lambda}(-\vec \beta)=\mathbb{I}.
\end{equation} Taking the $(E,\vec F)$ components, we obtain the transformation between $(E_0,\vec F_0)$ to $(E,\vec F)$: \begin{equation}
    E_0 = \Gamma(\beta)^2\left(E-2\frac{\vec{F}}{c}\cdot\vec\beta+\vec{\beta}^{\top}\cdot\mathbb{P}\cdot\vec{\beta}\right)
\end{equation}
\begin{equation}
    \vec F_0 = \Gamma(\beta)\left(\vec F - \Gamma(\beta)cE\vec\beta-c\mathbb P \cdot \vec\beta -\frac{\Gamma(\beta)}{\Gamma(\beta)+1}\left(c\Gamma(\beta)\vec{\beta}^{\top}\cdot\mathbb{P}\cdot\vec{\beta}-(2\Gamma(\beta)+1)\vec\beta\cdot\vec F\right)\vec\beta \right)
\end{equation}

On the other hand, the radiation-matter coupling term $G^\lambda$ is a covariant vector, with a Lorentz transformation 
\begin{equation}
    G^\lambda = \Lambda_\mu{}^\lambda G^\mu_0.
\end{equation}
Then, by applying transformation to the expression $G^\lambda_0(\mathcal{R}_0^{\lambda\mu})$, we can obtain the relation between $G^\lambda$ and $(E,\vec F)$ in the lab frame (directly using the index form can simplify the calculation technically).

Applying the transformation to $G^\lambda_0$ in the comoving frame, and we obtain the expression of $G^\lambda$:
\begin{equation}
\begin{aligned}
    G^{\lambda}&={\Lambda_\mu}^\lambda(-\vec\beta)\begin{pmatrix}
        G^0_0 \\ \vec{G}_0
    \end{pmatrix} 
    = {\Lambda_\mu}^\lambda(-\vec\beta)\begin{pmatrix}
        \sigma_0(E_0-aT_0^4) \\
        (\sigma_0+\chi_0){\vec{F}_0}/{c}
    \end{pmatrix} \\
    &= {\Lambda_\mu}^\lambda(-\vec\beta){\Sigma_\zeta}^\mu\begin{pmatrix}
            E_0 \\ \vec F_0 
        \end{pmatrix}-{\Lambda_\mu}^\lambda(-\vec\beta){\Sigma_\zeta}^\mu\begin{pmatrix}
            aT_0^4 \\ 0
        \end{pmatrix}, 
\end{aligned}
\end{equation}
where ${\Sigma_\zeta}^\mu = {\mathrm{diag}}\left(\sigma_0,\sigma_0+\chi_0,\sigma_0+\chi_0,\sigma_0+\chi_0\right)$ is the related absorption and scattering coefficients in the comoving frame. 
Now we substitute $(E_0,\vec F_0)$ with $(E,\vec F)$, and obtain
\begin{equation}
\label{Gsim}
    G^{\lambda}=(\sigma+\chi)\begin{pmatrix}
            E-{\vec{F}}/{c}\cdot\vec\beta \\ {\vec{F}}/{c}-\mathbb{P}\cdot\vec{\beta} 
        \end{pmatrix}-\chi\Gamma(\beta)^2\left(E-2\frac{\vec{F}}{c}\cdot\vec\beta+\vec{\beta}^{\top}\cdot\mathbb{P}\cdot\vec{\beta}\right)\begin{pmatrix}
            1 \\ \vec{\beta} 
        \end{pmatrix}-\sigma aT_0^4\begin{pmatrix}
            1 \\ \vec\beta
        \end{pmatrix},
\end{equation}
where $\sigma=\sigma_0\Gamma(\beta)$ and $\chi=\chi_0\Gamma(\beta)$. It can be verified that our results agree with \cite{MelonFuksman2021} if we preserve terms to the same order of $\vec\beta$. Then we calculate the derivatives of $G^{\lambda}$ as
\begin{align}
    \frac{\partial G^{\lambda}}{\partial E} &= (\sigma+\chi)\begin{pmatrix}
        1 \\ -\frac{\partial\mathbb{P}}{\partial E}\vec{\beta} 
    \end{pmatrix}-\chi\Gamma(\beta)^2\left(1+\vec{\beta}^{\top}\frac{\partial\mathbb{P}}{\partial E}\vec{\beta}\right)\begin{pmatrix}
        1 \\ \vec{\beta} 
    \end{pmatrix} ,\\
    \frac{\partial G^{\lambda}}{\partial( F_{\alpha}/{c})} &= (\sigma+\chi)\begin{pmatrix}
        -\beta_{\alpha} \\ \hat\alpha -\frac{\partial\mathbb{P}}{\partial ( F_{\alpha}/{c})}\vec{\beta} 
    \end{pmatrix}-\chi\Gamma(\beta)^2\left(-\beta_{\alpha}+\vec{\beta}^{\top}\frac{\partial\mathbb{P}}{\partial ( F_{\alpha}/{c})}\vec{\beta}\right)\begin{pmatrix}
        1 \\ \vec{\beta} 
    \end{pmatrix} ,\\
    \frac{\partial G^{\lambda}}{\partial T_0} &= -4\sigma aT_0^3\begin{pmatrix}
        1 \\ \vec\beta\\
    \end{pmatrix}, \\
    \frac{\partial G^{\lambda}}{\partial \beta_{\alpha}} &= \Gamma(\beta)^2\beta_\alpha G^{\lambda}-(\sigma+\chi) \begin{pmatrix}
        { F_{\alpha}}/{c} \\ \mathbb{P}\cdot \hat \alpha
    \end{pmatrix} -2\chi\Gamma(\beta)^2\left(-\frac{ F_{\alpha}}{c}+\vec\beta^\top\cdot\mathbb{P}\cdot\hat\alpha\right)\begin{pmatrix}
        1 \\ \vec{\beta} 
    \end{pmatrix} \nonumber \\ 
    &\quad -2\chi\beta_{\alpha}\Gamma(\beta)^4\left(E-2\frac{\vec{F}}{c}\cdot\beta+\vec{\beta}^{\top}\cdot\mathbb{P}\cdot\vec{\beta}\right)\begin{pmatrix}
        1\\\vec{\beta}
    \end{pmatrix} \nonumber
    \\
    & +\left[\chi\Gamma(\beta)^2\left(E-2\frac{\vec{F}}{c}\cdot\vec\beta+\vec{\beta}^{\top}\cdot\mathbb{P}\cdot\vec{\beta}\right)-\sigma aT_0^4\right]\begin{pmatrix}
        0\\ \hat \alpha
    \end{pmatrix},
\end{align}
where $\hat\alpha$ denotes the unit vector in direction $\alpha\ ( \alpha=x,y,z)$. Specifically, for $\beta=0$, we recover Eq.~\ref{eq:pGcomov}. 

Furthermore, for a 1D problem, e.g. the radiation propagates in the $x$-axis, we can further simplify the expressions into 
\begin{equation}
\begin{aligned}
    \frac{\partial G^{\lambda}}{\partial \mathcal{R}} &= \begin{pmatrix}
        \sigma_0&0\\0&\sigma_0+\chi_0
    \end{pmatrix}, \\
    \frac{\partial G^{\lambda}}{\partial \mathcal{H}} &= \begin{pmatrix}
        -4\sigma_0 aT_0^3& \left(\chi_0-\sigma_0 \right){F}/{c} \\  0 &-(\sigma_0+\chi_0) E\xi+\chi_0E-\sigma_0aT_0^4
    \end{pmatrix}\begin{pmatrix}
        \left(\frac{\partial p}{\partial T_0}\frac{\partial \varepsilon}{\partial p}\right)^{-1}& 0\\
        0 &{1}/({\rho c^2})
    \end{pmatrix},
\end{aligned}
\end{equation} 
which may further reduce the cost of iteration.

\section{Analytical Solution to the Cooling Test}
\label{sec:coolingfunction}
In this section, we present the analytical solution to the cooling test, where the initial gas velocity and radiation flux are both zero, and both radiation and gas are isotropic. We seek to verify the energy exchange between radiation and gas as they relax toward thermal equilibrium. We denote the initial gas pressure and radiation energy density as $p_0$ and $E_0$, respectively. We assume an ideal gas equation of state with an adiabatic index $\gamma$.

For convenience, we define $T_{\mathrm{eq}}$ as the equilibrium temperature, obtained by solving the equation
\begin{equation}
\label{equation::Teq}
    E_0+\frac{\hat c}{c}\frac{p_0}{\gamma-1}=aT_{\mathrm{eq}}^4+\frac{\hat c}{c}\frac{\rho R_g T_{\mathrm{eq}}}{\gamma-1}, 
\end{equation}
where $R_g$ is the ideal gas constant divided by the molar mass and $a$ is the radiation constant. We note that among the four roots of this quartic equation, only one is consistently positive and therefore the physical one.

Then, the time evolution of gas pressure $p(t)$, radiation energy density $E(t)$, gas velocity $v(t)$, and radiation flux $F(t)$ can be expressed as
\begin{equation}
    \left\{
    \begin{aligned}
    p(t) &= \rho R_g T_{\mathrm{eq}}\tau(t),\\
    E(t) &= E_0+\frac{\hat c}{c}\frac{p_0}{\gamma-1}-\frac{\hat c}{c}\frac{\rho R_g T_{\mathrm{eq}}\tau(t)}{\gamma-1},\\
    v(t) &= F(t) =0,
\end{aligned}
\right.
\end{equation}
where $\tau(t)$ is a dimensionless function of time $t$. From $p = \rho R_g T$, we have $\tau = T/T_{\mathrm{eq}}$. Substituting $E(t)$ into $\partial_t(\rho\varepsilon) = c\sigma_0(E-aT^4)$ gives the evolution equation for $\tau$:
\begin{equation}
    \partial_t\tau = c\sigma_0\beta_c\,(1-\tau)\Bigl(\tau^3+\tau^2+\tau+1+\frac{\hat c}{c\beta_c}\Bigr),
\end{equation}
The implicit solution of this ODE is:
\begin{eqnarray}
    \left[-\ln\left|\tau-1\right|+\frac{1-\mathcal C}{2}\ln\left|\upsilon^2+\left(\mathcal A+\mathcal B\right) \upsilon+\left(\mathcal A^2+\mathcal B^2-\mathcal A\mathcal B\right)\right|+\mathcal C\ln\left|\upsilon-\mathcal A-\mathcal B\right| \right. \\ \left.+\frac{8/3+\left({1-3\mathcal C}\right)\left(\mathcal A+\mathcal B\right)}{{\sqrt 3}(\mathcal A-\mathcal B)} 
    \left.\arctan \left(\frac{2\upsilon+{\mathcal A+\mathcal B}}{{\sqrt 3}(\mathcal A-\mathcal B)}\right)\right]\right|^{\tau}_{\tau_0}\nonumber =\left(4+\frac{\hat c}{c\beta_c}\right)c\sigma_0\beta_c t,
\end{eqnarray}
where $\upsilon=\tau+{1}/{3}$, $\beta_c\coloneqq{a(\gamma-1)T_{\mathrm{eq}}^3}/{\rho R_g}$, $\tau_0$ is the initial value of $\tau$, and
\begin{equation}
    \mathcal A, \mathcal B=\sqrt[3]{-\frac{\mathcal{D}}{2}\pm \sqrt{\mathcal{E}}},\quad \mathcal C=\frac{1}{3}+\frac{12(\mathcal A+\mathcal B)+20}{27(\mathcal A^2+\mathcal B^2+\mathcal A\mathcal B)},\quad \mathcal{D}=\frac{20}{27}+\frac{\hat c}{c\beta_c}, \quad \mathcal{E}=\frac{8}{729}+\frac{\mathcal{D}^2}{4}. \nonumber
\end{equation}
Several limiting regimes of the ODE can be identified, distinguished either by the value of $\beta_c$ relative to $\hat c/c$, or by the behavior near equilibrium ($\tau \to 1$).

When $\beta_c \gg \hat c/c$ (radiation-dominated), the constant term $\hat c/(c\beta_c)$ is negligible compared with the cubic polynomial $\tau^3+\tau^2+\tau+1$, and the relaxation follows $\partial_t T \propto -c\sigma_0\beta_c(T^4-T_{\mathrm{eq}}^4)$. The cooling timescale is $t_{\mathrm{cool}} \sim (c\sigma_0\beta_c)^{-1}$, independent of $\hat c$.

When $\beta_c \ll \hat c/c$ (gas-dominated, as in the outer regions of protoplanetary disks where $\beta_c \sim 10^{-7}$), the constant term dominates and the evolution simplifies to linear cooling: $\partial_t T \approx -\sigma_0\hat c\,(T - T_{\mathrm{eq}})$, with $t_{\mathrm{cool}} \sim (\sigma_0\hat c)^{-1}$. The reduced speed of light prolongs the physical cooling timescale by a factor $c/\hat c$.

Close to equilibrium ($\tau \to 1$, i.e., $T \approx T_{\mathrm{eq}}$), the ODE can be linearized regardless of $\beta_c$ or $\hat c$ by writing $\tau = 1-\delta$ with $\delta\ll 1$, yielding $\partial_t\delta = -\sigma_0(4c\beta_c + \hat c)\,\delta$. The corresponding cooling timescale is $t_{\mathrm{cool}} \sim [\sigma_0(4c\beta_c + \hat c)]^{-1}$, which smoothly interpolates between the two limits above: it reduces to $(4c\sigma_0\beta_c)^{-1}$ in the radiation-dominated regime and to $(\sigma_0\hat c)^{-1}$ in the gas-dominated regime. This confirms that thermal perturbations near a steady state always decay exponentially, regardless of $\beta_c$.

\section{An example of non-monotonic evolution}
\label{sec:nonmono}
As mentioned in the main text, the Newton-Raphson iteration method is employed for the implicit source terms. Nevertheless, this type of method requires the function to be monotonic, a condition that cannot always be satisfied in practical problems. We propose the following simplified case as an example. Consider a system of uniform gas and radiation where the scattering opacity is zero while the absorption opacity is non-zero. Suppose the system evolves toward an equilibrium state, where
at equilibrium, the radiation is isotropic in the gas comoving frame (the Eddington factor $f$ of the radiation is zero in the gas comoving frame) and the gas and radiation share the same temperature $T_{\mathrm{eq}}$. We select a special set of initial conditions such that the total momentum is zero, and that initially the radiation energy is simply
$E_0=aT_{\mathrm{eq}}^4$ but with a non-zero flux $\vec F_0$.
This implies that the initial gas temperature $T_0$ must be lower than $T_{\rm eq}$.
The energy exchange rate $G^0$ at the initial evolution stage is:
\begin{equation}
    G^{0} = \sigma\left(E_0 - \frac{\vec{F}_0}{c} \cdot \vec{\beta} - aT_0^4\right) = \sigma(aT_{\mathrm{eq}}^4 - aT_{0}^4) + \sigma\left(-\frac{\vec{F}_0}{c} \cdot \vec{\beta}_0\right),
\end{equation}
where $\sigma$ is the absorption coefficient, and $\vec \beta_0 = \vec v_0/c$ is the dimensionless initial gas velocity. As $T_0<T_{\rm eq}$,
the first term is positive. The second term is also positive, as the gas and the radiation move toward each other. Therefore, we have $G^0>0$, meaning that initially, energy is transferred from the radiation to the gas. Later on, there must be a stage where the reverse process occurs, such that the net energy exchange during the full relaxation process is $0$.
Consequently, the temporal evolution of $E_0$ is non-monotonic.

\section{Open Boundary Condition for Heating Problem}
\label{sec:phi}

As noted in Section \ref{sec:irrdisk}, the application of outflow boundary conditions at the $\pm z$ boundaries is necessary but non-trivial. To avoid the emergence of artifacts in the vicinity of the boundaries, we aim to establish a method capable of achieving smooth boundary transitions.
In this section, we investigate the radiation properties near the boundaries for a stationary 1D solution to the RHD equations, incorporating a heating source term $q>0$. We seek a time-independent solution, i.e., $\partial_t=0$, and the gas is assumed to be static with $\vec{v}=0$ for simplicity.

To derive this steady-state solution, we follow several steps: First, we identify a parameter $\varphi$ that is monotonic with $z$ for the time-independent solution; we then show this parameter is a monotonic function of the Eddington factor $f$; we finally conclude that for a given M1 closure relation, we must restrict $f$ to a monotonic subrange, meaning that $f$ usually cannot reach 1 in the boundary condition.
 
We assume $q(z)$ to be an even function of $z$ (e.g. for a symmetric disk) regardless of its specific forms, and under this assumption, the disk should have symmetry with respect to the $xy$ plane. 
The RHD equations can be simplified to
\begin{equation}
\begin{aligned} \label{eq:1Dradiationequations}
    0 &= q-c\rho\kappa(aT^4-E), \\
    \partial_zF_{z} &= c\rho\kappa(aT^4-E), \\
    \partial_ zP_{zz}  &= -\rho(\kappa+\sigma)({F_{z}}/{c}),
\end{aligned}
\end{equation}
where $\kappa$ is the absorption opacity, $\sigma$ is the scattering opacity, $E$ is the radiation energy density, $F_z$ is the $z$ component of radiation flux, and $P_{zz}$ is the $zz$ component of radiation pressure tensor.
Here, we have omitted the momentum equations of the gas, as our focus lies in the radiation part.
Given the symmetry of the solution with respect to $z$, it follows that $F_{z}(0)=0$. For simplicity, the subsequent discussion will be concentrated on the region $z\geqslant0$. By direct substitution and integration, we obtain
\begin{equation}
    F_{z}(z)=\int_0^zq(\zeta){\mathrm{d}}\zeta,
\end{equation}
and
\begin{equation}
    P_{zz}(z) = P_B - \int_{z_B}^z\rho(\kappa+\sigma) F_{z}(\zeta){\mathrm{d}}\zeta = P_B + \int_{z}^{z_B}\rho(\kappa+\sigma) F_{z}(\zeta){\mathrm{d}}\zeta
\end{equation}
where $z_B$ denotes the position of the upper boundary, and $P_B$ denotes the boundary value of $P_{zz}$.
Without loss of generality, we consider the $z>0$ region. Then, with $q\geqslant0$, $F_{z}$ is always non-negative and monotonically increasing with $z$. Actually, except for the midplane region where $q=0$, $F_z$ is always non-zero. Then, from Eq. \eqref{eq:1Dradiationequations}, it is straightforward to conclude that $P_{zz}$ is strictly monotonically decreasing with $z$. By definition, $\mathbb{P}_{zz}$ is a diagonal component of the radiation pressure tensor and is thus non-negative. This demands 
that $\mathbb{P}_{zz}\geqslant0$ for a non-zero $P_B$. 
We now consider the ratio
\begin{equation}
    \varphi \coloneqq \frac{F_{z}}{P_{zz}} = \frac{fE}{P_{zz}} = \frac{f}{P_{zz} /E} = \frac{f}{\xi_{zz}}.
\end{equation}
Since the numerator is increasing while the denominator is strictly decreasing, it follows that $\varphi(z)$ is strictly monotonically increasing with $z$. Here, $f$ denotes the Eddington factor. For general radiation intensity profiles, the value of $\varphi$ cannot be determined solely from $f$, except in the special cases $f=1$, where $\varphi=1$.

The core assumptions of the M1 method constrain the behavior of $\varphi$. In the M1 assumption, the intensity field is rotationally symmetric with respect to the direction of the total radiation flux. As a result, the matrix $\mathbb P$ is diagonal if we take the direction of $\vec F$ as one of the axis. Then, $\vec F$ is an eigenvector of the $\mathbb P$ with the eigenvalue $E\xi$, i.e., $\mathbb{P}\vec{F}=E\xi \vec{F}$ (for details, see \citealt{Levermore1984}). So that we have $\xi_{zz}=\xi$. Furthermore, the M1 method prescribes $\xi$ as a function of $f$: $\xi=\xi(f)$. Consequently, $\varphi=f/\xi$ is also a function of $f$. In the M1 closure adopted here, $\varphi$ is a well-defined function of $f$ through $\xi(f)$. For a general closure, however, $\xi$ may approach zero and the definition of $\varphi = f/\xi$ can then become ill-conditioned.

\begin{figure}[ht]
    \centering
    \includegraphics[width=0.65\linewidth]{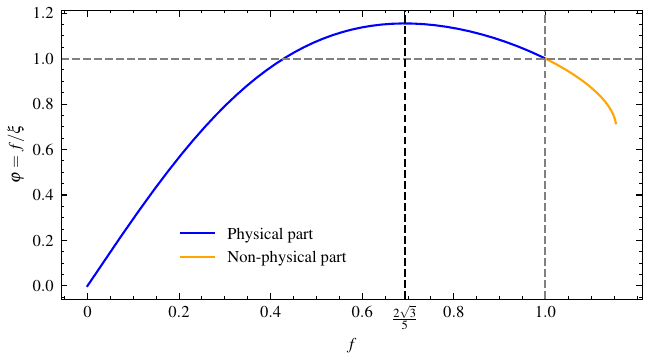}
    \caption{$\varphi - f$ relation given by Eq. \eqref{equ:xi-f}. Note that the branch extending beyond the physical range $f\in[0,1]$ is non-physical.}
    \label{fig:phi}
\end{figure}

These assumptions give rise to a significant consequence. If the M1 method is to be used to describe the solution, $\varphi$ should be monotonically increasing with $f$. Otherwise, there must exist distinct values $f_1 \ne f_2$ such that $\varphi(f_1)=\varphi(f_2)$.
Then, for $z_1,z_2$ corresponding to $f_1,f_2$, we have $\varphi(z_1)=\varphi(z_2)$, which contradicts the strict monotonicity of $\varphi(z)$. For the $\xi(f)$ relation given by Eq. \eqref{equ:xi-f}, $\varphi(f)$ is expressed as
\begin{equation}
    \varphi(f) = \frac{f}{\xi(f)} = \frac{3f}{5-2\sqrt{4-3f^2}}.
\end{equation}
The function $\varphi(f)$ is plotted in Fig. \ref{fig:phi}. It is readily observed that $\varphi$ is bounded and, simultaneously, non-monotonic for $f\in[0,1]$. This indicates that the choice of $P_B$ cannot be arbitrary; rather, we impose the requirement that the solution falls into the region where $\varphi(f)$ is indeed monotonic, which translates to the condition $f \leqslant {2\sqrt{3}}/{5}$. The largest allowable value for a specific problem may change; we take the boundary value of $f$ as the largest allowable value, namely $f_B={2\sqrt{3}}/{5}$. Based on this boundary condition, $P_B(f_B)$ can be calculated, and in turn, $P_{zz}$ and $E$ can be solved. For the physical perspective, this upper limit of the Eddington factor is not surprising, since the thermal emission is isotropic and the outcoming radiation cannot be perfectly collimated. 

It is important to note that in the above discussion, the assumption of symmetry with respect to the $xy$-plane is made solely for convenience. For a radiating physical disk, $F_{z}$ must change sign at some position. By setting this position as $z=0$, our discussion remains valid. We further note that the monotonicity issue exists for most commonly used $\xi(f)$ relations in the M1 method. In these relations, it is generally ensured that $\xi\geqslant 1/3$, which prevents the divergence of $\varphi$. However, in several classical choices of $\xi(f)$ relations presented in \citet{Levermore1984}, truncation of the domain of $f$ is required to keep $\varphi(f)$ monotonic as well. For instance, in the Minerbo closure \citep{1978JQSRT..20..541M}, the allowable range is $f\leqslant \sqrt{3}/3$. Generally speaking, if $\varphi(f)$ is to be monotonic over the entire range $f\in[0,1]$, a necessary condition is $\varphi(f)\leqslant \varphi(1)=1$, and consequently, $\xi(f)\geqslant f$ --- a condition not satisfied by the classical choices.

\section{Comparison with 1D Theoretical Model}\label{appendixF}
Herein, we detail the methodology for comparing simulation results with 1D theoretical predictions. We primarily adopt the approach outlined in \cite{ShojiMori2019} and follow the notation conventions therein, with the differences highlighted. In our simulations, both the Planck mean opacity and Rosseland mean opacity are temperature- and density-dependent. Accordingly, we adopt the simulation-derived Planck mean opacity $\kappa_{\mathrm{P}}$ for both the energy-weighted opacity $\kappa_{J\mathrm{th}}$ and Planck function-weighted opacity $\kappa_{B\mathrm{th}}$, while adopting the simulation-derived Rosseland mean opacity $\kappa_{\mathrm{R}}$ for the flux-weighted opacity $\kappa_{H\mathrm{th}}$. The 1D temperature profile is derived via the following procedure. We define $z$ as the vertical coordinate perpendicular to the disk midplane. Denoting the upper and lower boundaries as $z_\pm$, we first integrate the flux moment $H$ using the ray-tracing-derived irradiation heating rate $q$:
\begin{equation}
    H(z) = H(z_-) + \frac{1}{4\pi}\int_{z_-}^{z} q(\zeta) \dd\zeta.
\end{equation}
We next integrate to obtain the pressure moment $K$:
\begin{equation}
    K(z) = K(z_-) - \int_{z_-}^{z} \rho(\zeta)\kappa_{\mathrm{R}}(\zeta)H(\zeta)\dd\zeta.
\end{equation}
Subsequently, using the M1 closure relation
\begin{equation}
    K = \frac{1}{3}\left(5-2\sqrt{4-3\frac{H^2}{J^2}}\right)J, 
\end{equation}
the energy moment $J$ is solved as 
\begin{equation}
    J = \frac{5K + 2\sqrt{4K^2 - 3H^2}}{3}.
\end{equation}
We note that this is an improvement over the Eddington approximation ($K=J/3$) used in \cite{ShojiMori2019}, as the atmosphere region of the disk is far from optically thick. Additionally, when solving the quadratic equation for $J$, only the larger root is retained; this is because the smaller $f$ branch (and thus larger $J$ branch) corresponds to the physical root, as detailed in Appendix \ref{sec:phi}.
The equilibrium temperature $T(z)$ is finally derived from local energy balance as 
\begin{equation}
    T(z) = \left[\frac{\pi}{\sigma_{\mathrm{SB}}}\left(\frac{q}{4\pi \rho(z)\kappa_{\mathrm{P}}(z)} + J(z)\right)\right]^{1/4},
\end{equation}
where $\sigma_{\mathrm{SB}}$ is the Stefan-Boltzmann constant. 

A distinct boundary condition is also employed herein. Based on our analysis presented in Appendix \ref{sec:phi}, a suitable boundary condition for M1 radiation is $H/J=f_B=2\sqrt{3}/5$ and $K/J=\xi(f_B)=3/5$, leading to
\begin{equation}
    \frac{H(z_+)}{K(z_+)} =- \frac{H(z_-)}{K(z_-)} = \frac{f_B}{\xi(f_B)} = \frac{2\sqrt{3}}{3}.
\end{equation}
Subsequently, following an approach analogous to that presented in \cite{ShojiMori2019}, we solve for $H(z_-)$ and $K(z_-)$, which serve as the initial conditions required for the integration procedures. 

It is noted that in the global simulation, the spherical $r(\theta-\pi/2)$ is used as the equivalent of $z$, given that we considered only thin disks ($|\theta-\pi/2|\ll 1$). It is found that despite the system not being strictly one-dimensional, the simulation results are in good agreement with the theoretical solutions.

\bibliographystyle{raa}
\bibliography{bibtex}

\end{document}